\documentclass[
reprint,
showkeys,
nofootinbib,
floatfix,
amsmath,amssymb,
aps
prl
]{revtex4-1}
\usepackage[marginal]{footmisc}
\usepackage{graphicx}
\usepackage{xcolor}
\usepackage{dcolumn}
\usepackage{bm}
\usepackage[colorlinks,allcolors=blue,CJKbookmarks=True]{hyperref}

\makeatletter
\newenvironment{widefigurehere}[1]{%
  \def\nextwidefigure{#1}
  \par\onecolumngrid\vfill\noindent
  \begin{minipage}{\textwidth}\def\@captype{figure}\centering
}{\end{minipage}\par\nextwidefigure\newpage\twocolumngrid}
\makeatother

\begin{document}
\title{Imprints of a cosmological bounce on gravitational waves from first-order phase transitions}
\author{Yuan-Jie Li}
\email{liyuanjie23@mails.ucas.ac.cn}
\affiliation{
International Centre for Theoretical Physics Asia-Pacific, University of Chinese Academy
of Sciences, 100190 Beijing, China
}
\affiliation{
Taiji Laboratory for Gravitational Wave Universe, University of Chinese Academy of Sciences, 100049 Beijing, China
}
\author{Jing Liu}
\email{liujing@ucas.ac.cn}
\affiliation{
International Centre for Theoretical Physics Asia-Pacific, University of Chinese Academy of Sciences, 100190 Beijing, China
}
\affiliation{
Taiji Laboratory for Gravitational Wave Universe, University of Chinese Academy of Sciences, 100049 Beijing, China
}
\author{Zong-Kuan Guo}
\email{guozk@itp.ac.cn}
\affiliation{
Institute of Theoretical Physics, Chinese
Academy of Sciences, P.O. Box 2735, Beijing 100190, China
}
\affiliation{
School of Physical Sciences, University of Chinese Academy of Sciences, No.19A Yuquan
Road, Beijing 100049, China
}
\affiliation{
School of Fundamental Physics and Mathematical Sciences, Hangzhou Institute for Advanced Study, University of Chinese Academy of Sciences, Hangzhou 310024, China
}
\hypersetup{pdftitle={Imprints of a cosmological bounce on gravitational waves from first-order phase transitions}}
\begin{abstract}
A thermal sector in a bouncing universe can undergo inverse and direct first-order phase transitions during contraction and expansion, respectively, producing gravitational waves in both phases.
We use lattice simulations to study the effects of contraction, expansion, and propagation through a nonsingular bounce on the combined present-day gravitational-wave energy spectrum.
The simulation results show that the spectrum generated during contraction has a lower collision-peak wavenumber and amplitude than that generated during expansion.
Furthermore, propagation through the bounce enhances long-wavelength gravitational waves and introduces spectral breaks governed by two characteristic scales.
These results provide a new observable prediction for bouncing cosmologies and offer a novel avenue to test the bounce scenario and probe the cosmological evolution across the bounce.
\end{abstract}
\maketitle
\section{Introduction}
A first-order phase transition (FOPT) in the early Universe can produce a stochastic background of gravitational waves (GWs)~\cite{Kosowsky1992,KosowskyTurner1993,Kamionkowski1994,Hindmarsh2014,Cutting2018}, which carries valuable information about both the cosmic evolution and underlying fundamental physics. During an FOPT, bubbles of the true vacuum phase nucleate and expand, and gradients in the scalar field generate anisotropic stress when the bubbles collide~\cite{Bian:2026xdm}. The GW signal from bubble collisions has been calculated within the envelope approximation using numerical simulations and analytic stress correlators~\cite{KosowskyTurner1993,Kamionkowski1994,HuberKonstandin2008,JinnoTakimoto2017}, while lattice simulations further capture the contribution from scalar-field oscillations around the true vacuum~\cite{Kim2015BubbleCollisions,Cutting2018,Cutting2021,Di:2020kbw}. In a plasma, bulk fluid motion supplies a further source that can persist after the collisions~\cite{Hindmarsh2014,Hindmarsh2015,Hindmarsh2017,Cai:2023guc,Zou:2026hnb}. The characteristic source lengths and time scales determine the emitted spectrum~\cite{HuberKonstandin2008,Caprini2009,Hindmarsh2017,Cutting2018,Wang:2025eee,Huang2016ElectroweakEchoes}, while subsequent propagation makes it sensitive to the cosmological history~\cite{Watanabe2006,Saikawa2018,Hook2021,Jiang:2015qor,Zou:2026wzi}.

In a bouncing cosmology, GWs generated during contraction can propagate into the expanding Big Bang Universe, making their spectrum sensitive to the intervening bounce~\cite{Zhu2026BounceEchoes}. In a nonsingular bouncing cosmology, the scale factor reaches a finite minimum and the Hubble parameter changes sign~\cite{Ilyas2020DHOSTBounce}. Nonsingular solutions have been constructed with a ghost-condensate scalar field~\cite{Buchbinder2007,CaiEassonBrandenberger2012,Koehn2014,CaiWilsonEwing2014Bounce} and with quantum-geometric effects in loop quantum cosmology~\cite{AshtekarPawlowskiSingh2006PRL,Ashtekar2006,AshtekarCorichiSingh2008}. Radiation can exist during the contracting phase, for example in scalar-field bounces, radiation-fluid quantum cosmologies, and warm loop quantum cosmology~\cite{Peter2002,Molinari2024,Barboza2020,BhattacharyaCaiDas2013RadiationBounce}. Primordial tensor fluctuations can be generated during contraction~\cite{FinelliBrandenberger2002,WilsonEwing2013,Chowdhury2015,Raveendran2018,CaiQiu2009LeeWick,Qiu2011BouncingGalileon}, and their evolution into the expanding phase has been studied in classical and quantum bounce backgrounds~\cite{Peter2006,Finelli2008,WilsonEwing2013,Chowdhury2015,Raveendran2018,Cai2013TwoFieldBounce,HuPaulQiu2024TensorBounce}. In this work, we consider a new class of GW sources during the contracting phase of a bouncing universe, namely an inverse FOPT triggered by the rising radiation temperature during contraction. Bubble nucleation and the subsequent scalar-field evolution determine both the tensor amplitude and its time derivative before the bounce.

An approximately adiabatic radiation bath heats up in contraction and cools down in expansion. A sector that undergoes a direct FOPT to break a symmetry as it cools can therefore first undergo an inverse FOPT restoring the symmetry as it heats up. Both processes involve vacuum tunneling and bubble nucleation, and such heating-induced FOPTs have also been studied in the context of reheating and superheated matter~\cite{BuenAbad2023,Barni2024,BarniTesi2026}.

Previous calculations have examined how cosmic expansion affects GW production from bubble collisions~\cite{Zhong2022,Yamada2026,YamadaMaximal2026}. In this paper, we consider for the first time an FOPT in a contracting background and compare the effects of contracting and expanding backgrounds on the FOPT dynamics and the resulting GW signals. In a bouncing universe, the scalar field evolves with opposite signs of Hubble friction during contraction and expansion, and the GWs generated during contraction subsequently traverse the bounce. We simulate the scalar-field sources in both radiation-dominated phases and propagate the tensor state generated during contraction through a family of nonsingular bounce backgrounds, keeping the FOPT parameters fixed to isolate the effect of the spacetime background. We find that, for identical FOPT parameters, contraction yields fewer nucleated bubbles and a GW energy spectrum with a lower collision-peak wavenumber and smaller amplitude than expansion. Moreover, propagation through the bounce significantly amplifies long-wavelength GWs generated during contraction and imprints spectral breaks governed by two characteristic bounce scales, which can give rise to a distinct valley in the combined present-day GW energy spectrum.

Section~\ref{sec:model} describes the background and physical model. Section~\ref{sec:methods} presents the lattice simulations, tensor propagation, and conversion to the present-day GW energy spectrum. Section~\ref{sec:results} first compares the GW energy spectra generated during contraction and expansion, and then obtains the evolution of the GW energy spectrum during contraction and through the bounce, as well as the combined present-day GW energy spectrum from both FOPTs. Section~\ref{sec:discussion} presents our conclusions and discussion. Appendixes~\ref{app:transfer} and \ref{app:extraction} give the transfer and normalization formulas and the extraction-time check. Throughout this work, we adopt natural units with $c=\hbar=1$ for convenience, and $\overline{M}_{\rm Pl}=(8\pi G)^{-1/2}$ denotes the reduced Planck mass.

\section{Background and physical model}
\label{sec:model}
\subsection{Radiation contraction and expansion}

We prescribe a spatially flat
Friedmann--Lema\^{\i}tre--Robertson--Walker background with a minimum
scale factor $a_b$ at conformal time $\eta=0$. Cosmic time satisfies
$dt=a\,d\eta$. The scalar field undergoing the FOPT evolves as a spectator on
this background.

To model the nonsingular bounce phase, we adopt a quadratic parametrization of
the scale factor in conformal time, as used in studies of primordial
tensor perturbations~\cite{Chowdhury2015}. This evolution can be
realized in general relativity with pressureless matter and a
negative-energy fluid satisfying $p=\rho/3$~\cite{Finelli2008}.
An explicit scalar-field realization consists of a canonical scalar
field and a noncanonical ghost field, which reproduce the two
components, respectively~\cite{Raveendran2018}.
We join this bounce phase to radiation-dominated contraction
and expansion:
\begin{equation}
a(\eta)=
\begin{cases}
a_b\left(1+\eta^2/\eta_b^2\right),
& |\eta|\leq\eta_j,\\[2pt]
a_j+C\left(|\eta|-\eta_j\right),
& |\eta|>\eta_j,
\end{cases}
\label{eq:background}
\end{equation}
where $\eta_b>0$ sets the characteristic conformal-time scale of the
bounce, $\eta=\pm\eta_j$ are the junction times connecting the bounce phase to the radiation-dominated epochs, and
$a_j=a(\pm\eta_j)$ is their common scale factor. We define
$q\equiv\eta_j/\eta_b$.
The physical Hubble parameter is $H=a'/a^2$, where primes denote
derivatives with respect to $\eta$. The constant $C>0$ fixes its
radiation-era evolution, with $H=-C/a^2$ during contraction and
$H=C/a^2$ during expansion.
In the absence of a surface stress layer~\cite{DeruelleMukhanov1995},
we impose continuity of $a$ and $a'$ at $\eta=\pm\eta_j$. These
conditions give
\begin{equation}
a_j=a_b+\frac{C\eta_j}{2},
\qquad
\eta_b^2=\frac{2a_b\eta_j}{C}.
\label{eq:matching}
\end{equation}

\begin{figure*}[!t]
\centering
\includegraphics[width=0.9\textwidth]{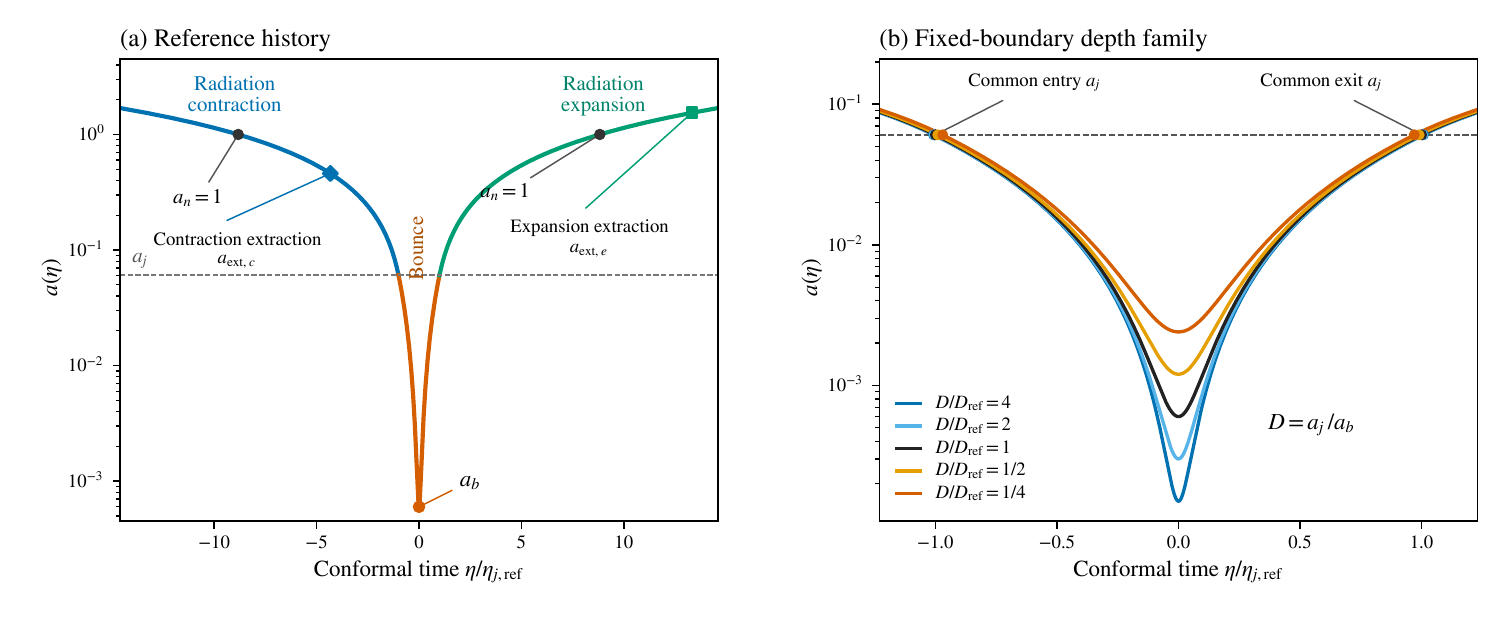}
\caption{
Evolution of the scale factor across the bounce.
The left panel locates the FOPTs at their common
reference scale factor $a_n$ and the simulation extraction points at $a_{\mathrm{ext},\mathrm c}$ and
$a_{\mathrm{ext},\mathrm e}$ in the contracting and expanding
cases, respectively. The right panel shows backgrounds with different compression
depths $D$ at fixed $C$ and a common scale factor $a_j$ at the two
junction times.
}
\label{fig:background}
\end{figure*}

To characterize the degree of contraction during the bounce phase, we define the compression depth as
\begin{equation}
D\equiv\frac{a_j}{a_b}=1+q^2,
\label{eq:compression-depth}
\end{equation}
which measures the ratio of the scale factor at the junction times to its minimum value at the bounce.
Figure~\ref{fig:background} illustrates the background evolution. In particular, the right panel shows a family of bounce backgrounds with different compression depths $D$ at fixed $C$ and $a_j$, for which the matching conditions in Eq.~\eqref{eq:matching} determine $\eta_j$ and $\eta_b$.
All backgrounds in this family share the same scale factor,
radiation density, and magnitude of the Hubble parameter at entry
into and exit from the bounce phase.

\subsection{Scalar-field FOPTs}

In a thermal background, the quadratic and cubic coefficients of the effective potential depend on temperature, which reverses the relative depth of the two local minima between the heating and cooling epochs. Evaluating the effective potentials at the respective nucleation temperatures, we parameterize them as
\begin{equation}
 V_s(\phi)
 = \frac{1}{2}m_s^2\phi^2
 - \frac{\delta_s}{3}\phi^3
 + \frac{\lambda}{4}\phi^4,
 \label{eq:potential}
\end{equation}
where $s=\mathrm e,\mathrm c$ labels the expanding and contracting
cases, respectively, $\lambda>0$ is the quartic coupling,
and $m_s^2$ and $\delta_s$ are temperature-dependent dimensionful coefficients held fixed during each simulation.
We choose the two local minima to lie at $\phi=0$ and $\phi=v$,
with the same $v>0$ in both cases.

\begin{figure}[!htbp]
 \centering
 \includegraphics[width=\columnwidth]{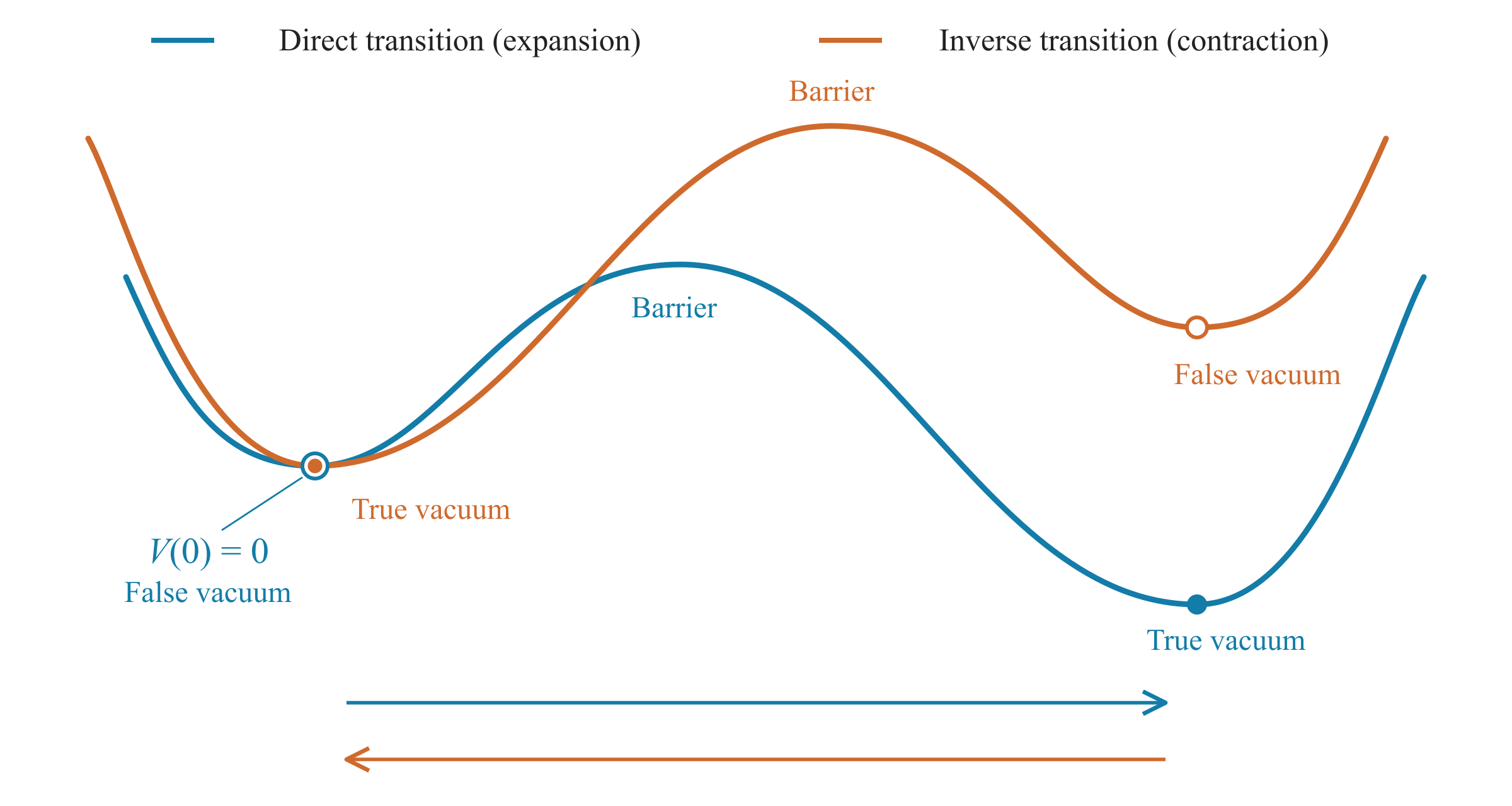}
 \caption{Schematic effective potentials for the direct FOPT during cooling (blue) and the inverse FOPT during heating (orange). An open circle marks the false vacuum and a filled circle the true vacuum of each potential.}
 \label{fig:potential}
\end{figure}

Figure~\ref{fig:potential} illustrates the two FOPTs.
During expansion, the direct FOPT proceeds from the false
vacuum at $\phi=0$ to the true vacuum at $\phi=v$, while during contraction,
the inverse FOPT proceeds from $\phi=v$ to $\phi=0$.\footnote{In a realistic thermal potential, the temperature-dependent position of the broken-phase minimum during the inverse FOPT may differ slightly from $v$, as may other FOPT parameters. To isolate the effect of cosmic expansion versus contraction, we neglect such differences and set the FOPT parameters, including the vacuum energy difference and nucleation rate, to be identical in both cases.}
The two potentials are related by
\begin{equation}
 V_{\mathrm c}(\phi)
 =V_{\mathrm e}(v-\phi)-V_{\mathrm e}(v).
 \label{eq:potential_reflection}
\end{equation}
This symmetry ensures that the two FOPTs share the same false-to-true vacuum energy difference and hence the same FOPT strength. Moreover, because the two potentials are mirror images of each other across $\phi=v/2$, their critical bubble profiles have identical radii and wall thicknesses, differing only in the direction of field tunneling between $\phi=0$ and $\phi=v$.
For the direct and inverse FOPTs, we further assume equal scale factors at nucleation and adopt the common normalization
\begin{equation}
a_{n,\mathrm{c}}=a_{n,\mathrm{e}}\equiv a_n=1,
\label{eq:an-normalization}
\end{equation}
where the subscript $n$ denotes evaluation at the nucleation time.
Together with the equal magnitudes of the Hubble parameter at nucleation, these conditions ensure that all FOPT parameters are identical in both cases, so that any difference in the resulting GW signals arises purely from the contracting versus expanding cosmological background.
The dimensionless variables and parameter values used in the
simulations are specified in Sec.~\ref{sec:methods}.

We evolve the scalar equation $\phi''+2\mathcal H\phi'-\nabla^2\phi+a^2V_{s,\phi}=0$ in comoving spatial coordinates, where $\mathcal H=a'/a$ is the conformal Hubble parameter,
$V_{s,\phi}\equiv\partial V_s/\partial\phi$, and $\nabla^2$
is the Laplacian. The Hubble friction term changes sign between the two cases.

The semiclassical description of false-vacuum decay gives a rate for nucleating bubbles~\cite{Coleman1977,Linde1983}. We adopt an exponential nucleation history~\cite{Turner1992,KosowskyTurner1993}, with rate per unit proper volume and proper time
\begin{equation}
 \Gamma(t)=|H_n|^4\exp[\beta(t-t_n)] ,
 \label{eq:nucleation}
\end{equation}
where $t_n$ is the cosmic time at nucleation,
$H_n=H(t_n)$ is the Hubble parameter at that time, and
$\beta=\left.d\ln\Gamma/dt\right|_{t_n}$ characterizes
the inverse time scale of bubble nucleation.

\subsection{Tensor evolution and GW energy spectrum}

For the tensor perturbation defined by $g_{ij}=a^2(\delta_{ij}+h_{ij})$, the transverse-traceless part of the scalar stress gives~\cite{Dufaux2007,GarciaBellido2008}
\begin{equation}
 h_{ij}''+2\mathcal H h_{ij}'-\nabla^2h_{ij}
 =\frac{2}{\overline M_{\rm Pl}^2}[\partial_i\phi\,\partial_j\phi]^{\rm TT},
 \label{eq:sourced}
\end{equation}
where the superscript $\mathrm{TT}$ denotes
the transverse-traceless projection.
With the source switched off, each Fourier component of $\mu_{ij}=ah_{ij}$ obeys~\cite{Grishchuk1975}
\begin{equation}
 \mu_k''+(k^2-a''/a)\mu_k=0 ,
 \label{eq:transfer}
\end{equation}
where $k=|\boldsymbol{k}|$ is the comoving wavenumber.
Tensor indices are suppressed on the Fourier components
$h_k$ and $\mu_k=a h_k$.
The modes evolve as free oscillators during the radiation-dominated epochs.

We define the GW energy spectrum as
\begin{equation}
 \Omega_{\rm GW}(k)
 =\frac{1}{\rho_c}\frac{d\rho_{\rm GW}}{d\ln k},
 \qquad
 \rho_c=3\overline M_{\rm Pl}^{\,2}H^2,
\end{equation}
where $\rho_{\rm GW}$ is the GW energy
density and $\rho_c$ is the critical energy density.
For statistically independent FOPTs, the total spectrum
is the sum of the GW energy spectra from contraction and expansion, evaluated at the same epoch.

\section{Numerical setup}
\label{sec:methods}
\subsection{Lattice simulations and bubble nucleation}
We define the field and mass scales by
\begin{equation}
 f_*=v,
 \qquad
 \omega_*=\sqrt{\lambda}\,v.
 \label{eq:lattice_units}
\end{equation}
Since each potential has a local minimum at $\phi=v>0$,
the stationarity condition gives
$m_s^2=\delta_s v-\lambda v^2$.
Defining $c_{V,s}\equiv\delta_s/(\lambda v)$ and using
$\omega_*^2=\lambda v^2$, we obtain
\begin{equation}
 \frac{m_s^2}{\omega_*^2}
 =\frac{\delta_s v-\lambda v^2}{\lambda v^2}
 =c_{V,s}-1.
\end{equation}
With the dimensionless field $x=\phi/f_*$, the potential
therefore takes the form
\begin{equation}
 \widetilde V_s(x)
 \equiv\frac{V_s(f_*x)}{\omega_*^2f_*^2}
 =\frac{x^4}{4}
 -\frac{c_{V,s}x^3}{3}
 +\frac{(c_{V,s}-1)x^2}{2}.
 \label{eq:potential_shape}
\end{equation}
We use $c_{V,\mathrm e}=1.3$ for the direct FOPT and
$c_{V,\mathrm c}=1.7$ for the inverse FOPT.

We implement bubble nucleation in \textsc{CosmoLattice}~\cite{CosmoLattice} and simulate the nonlinear dynamics of bubble growth and collisions, as in field simulations of vacuum FOPTs~\cite{Cutting2018,Cutting2021,Li:2026hef,Zou:2025sow,Li:2023yzq}. We initialize the field in the false vacuum in each case.
The lattice contains $512^3$ sites in a periodic box of comoving side $L=512\omega_*^{-1}$, with comoving lattice
spacing $\Delta x=L/512=\omega_*^{-1}$. We use leapfrog integration~\cite{Figueroa2021} with a conformal
time step $\Delta\eta=0.1\omega_*^{-1}$.
We define the dimensionless conformal time as
$\tau_{\rm sim}=\omega_*(\eta-\eta_{\rm start})$,
where $\eta_{\rm start}$ is the initial conformal time
of the simulation in each case.
The time origins are chosen so that nucleation occurs at $\tau_{\rm sim}=10$ in both cases.

We set $|H_n|=0.01\,\omega_*$ and $\beta/|H_n|=100$ in both cases.
We obtain the critical bubble profiles from the corresponding
effective potentials using \textsc{FindBounce}~\cite{Guada2020}. We approximate these profiles by
a hyperbolic-tangent form with radius
$R_{\rm inj}=10.06\omega_*^{-1}$ and wall-thickness parameter
$\ell_w=3.05\omega_*^{-1}$.
We sample candidate bubbles from a Poisson process with mean $L^3 a^4\Gamma\,d\eta$ in a conformal time interval $d\eta$ and draw their centers uniformly in the comoving box.
We accept a candidate center when the field averaged over
a sphere of proper radius $R_{\rm inj}$ lies on the
false-vacuum side of the midpoint between the two vacuum
field values.

For each case, we perform five independent realizations with identical physical and numerical parameters and different random seeds.
We estimate the time at which the volume
fraction of the target phase reaches $0.99$.
The mean completion times are $\tau_{\rm sim}=25.88\pm0.03$
and $25.41\pm0.01$ for contraction and expansion, respectively,
where the uncertainties denote the sample standard deviations
over five realizations. The scalar and tensor fields continue to evolve until $\tau_{\rm sim}=64$.
We calculate the GW energy spectrum for each realization and then take the ensemble average.
After the FOPT completes, we follow the subsequent propagation of the GWs through the cosmological background using the source-free linear transfer method, taking the GW configurations extracted from the lattice simulations as the common input data for all propagation calculations. Appendix~\ref{app:extraction} quantifies late-time changes in selected high-wavenumber windows.

\subsection{Tensor propagation and spectral analysis}

We extract $h_{ij}$ and $h_{ij}'$ from the lattice simulation outputs and propagate the resulting GWs through the cosmological background according to Eq.~\eqref{eq:transfer}. We retain the sums of $|\mu_k|^2$, $|\mu_k'|^2$, and $\mathrm{Re}(\mu_k\mu_k'^{*})$ at each distinct lattice radius in Fourier space, where a superscript $*$ denotes complex conjugation. The cross term carries the phase information that enters the final energy spectrum.
We denote the scale factors at extraction in the contracting
and expanding cases by $a_{\mathrm{ext},\mathrm c}$ and
$a_{\mathrm{ext},\mathrm e}$, respectively.
The complete transfer and the spectral estimator are given in Appendix~\ref{app:transfer}.

We evaluate the oscillation-averaged spectrum once the modes
are well inside the Hubble radius and redshift it to the
present assuming an adiabatic thermal history
\cite{Isaacson1968,Watanabe2006,Saikawa2018}.
We present the spectra as $h_{100}^2\Omega_{\rm GW,0}/F^4$
against $k\omega_*^{-1}$, where $F=f_*/\overline M_{\rm Pl}$ and
$h_{100}=H_0/(100\,\mathrm{km\,s^{-1}\,Mpc^{-1}})$,
factoring out the $F^4$ dependence on the scalar-field scale.
The subscript $0$ denotes the present time, and $H_0$
is the present-day Hubble parameter.
The normalization and conversion to physical scales are
given in Appendix~\ref{app:transfer}.

\section{GW energy spectra}
\label{sec:results}
\subsection{The effects of expansion and contraction}

\begin{figure}[!htbp]
\centering
\includegraphics[width=\columnwidth]{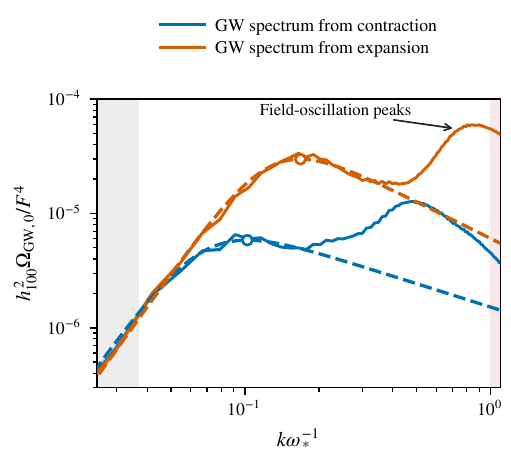}
\caption{GW energy spectra generated in contracting
(blue) and expanding (orange) radiation-dominated backgrounds at
$\tau_{\rm sim}=64$, showing both collision and scalar-field
oscillation peaks. Solid curves show the means of five independent
realizations, with shaded bands indicating the sample standard
deviations. Dashed curves show the broken-power-law fits to the
collision peaks, extended beyond the fitting intervals, and open circles
mark the fitted maxima. Both spectra use the same radiation-era
normalization and thermal redshift factor. The GW energy spectrum from
contraction serves as the input reference before propagation through the
bounce phase. Gray shading marks $k<3(2\pi/L)$, where few modes contribute,
and pink shading marks $k\Delta x\geq1$, where spatial resolution
affects the spectrum.}
\label{fig:sources}
\end{figure}

Figure~\ref{fig:sources} compares the GW energy spectra produced
during contraction and expansion for identical FOPT parameters, which are extracted from the lattice simulations at $a_{\mathrm{ext},\mathrm c}$ and
$a_{\mathrm{ext},\mathrm e}$, respectively. Note that here we do not include the effect of subsequent propagation on the GW energy spectrum, so that Fig.~\ref{fig:sources} purely isolates how the contracting versus expanding cosmological background during the FOPT shapes the GW energy spectrum at the end of the FOPT. As we will see in the next subsection, the GWs generated during contraction are subsequently amplified significantly when traversing the bounce phase.

The bubble distribution characterizes the source length scale.
The mean
physical bubble separation is
\begin{equation}
 R_*=\frac{a_*L}{N_b^{1/3}},
 \label{eq:bubble_separation}
\end{equation}
where $a_*$ is the scale factor at FOPT completion (distinct from the later simulation extraction scale factor $a_{\rm ext}$) and $N_b$ is the total number of nucleated bubbles.
The mean bubble counts from five realizations are
$N_b=20\,580\pm38$ during contraction and
$N_b=32\,885\pm47$ during expansion, where the errors denote
the sample standard deviations. The corresponding mean
physical separations are $R_*\omega_*\simeq15.69$ and $18.46$,
respectively.
The completion scale factors are
$a_{*,\mathrm c}=0.84$ and $a_{*,\mathrm e}=1.155$, so the
corresponding comoving separations $R_*/a_*$ are
$18.68\,\omega_*^{-1}$ and $15.98\,\omega_*^{-1}$, respectively.

The spectra contain a low-wavenumber peak associated with bubble
collisions and a higher-wavenumber peak produced by subsequent
scalar-field oscillations, where the latter corresponds to the effective
mass of the scalar field at the true vacuum~\cite{Cutting2018,Cutting2021}.
We focus on the collision peak and fit it with a smooth broken
power law,
\begin{equation}
 \mathcal S_s(k)=A_s
 \frac{3+b_s}
 {b_s(k/k_{{\rm pk},s})^{-3}
 +3(k/k_{{\rm pk},s})^{b_s}},
 \label{eq:collision_peak_fit}
\end{equation}
where $\mathcal S_s=h_{100}^2\Omega_{{\rm GW},0,s}/F^4$,
$k_{{\rm pk},s}$ is the fitted comoving
wavenumber of the collision peak, $A_s=\mathcal S_s(k_{{\rm pk},s})$
is its amplitude, and $b_s>0$ determines the ultraviolet
slope, $\mathcal S_s\propto k^{-b_s}$. We fix the rising slope
to $3$ and fit $A_s$,
$k_{{\rm pk},s}$, and $b_s$.
The fitting intervals are $0.04\,\omega_*\leq k\leq0.18\,\omega_*$ for
contraction and $0.04\,\omega_*\leq k\leq0.35\,\omega_*$ for expansion,
excluding the higher-wavenumber peaks. Fits to the mean spectra
give
\begin{equation}
 \begin{aligned}
 k_{{\rm pk},\mathrm c}&\simeq0.102\,\omega_*,
 & A_{\mathrm c}&\simeq5.84\times10^{-6},\\
 k_{{\rm pk},\mathrm e}&\simeq0.168\,\omega_*,
 & A_{\mathrm e}&\simeq2.99\times10^{-5}.
 \end{aligned}
 \label{eq:collision_peak_results}
\end{equation}
The collision peak from expansion therefore has approximately $1.65$
times the wavenumber and $5.11$ times the spectral amplitude of
the peak from contraction.

The peak shift reflects changes in the source evolution in
comoving coordinates. For the prescribed nucleation rate
$\Gamma(t)$, the rate per unit comoving volume and conformal time
is $a^4\Gamma$~\cite{Yamada2026}. Its logarithmic growth rate is
$d\ln(a^4\Gamma)/d\eta=a\beta+4\mathcal H$. The expansion term increases this rate in
the expanding case and decreases it in the contracting case.
Together with the background dependence of bubble growth, this
changes the bubble distribution in the comoving volume.
The smaller measured comoving separation in the expanding case
is consistent with its higher collision-peak wavenumber.

The amplitude difference can be understood from the evolution of
the energy available to the source relative to the radiation
background. With the same constant false-to-true vacuum energy difference
$\Delta V$ in both cases and $\rho_{\rm rad}\propto a^{-4}$,
the ratio $\Delta V/\rho_{\rm rad}$ grows during expansion and
falls during contraction~\cite{Yamada2026}. Matching this ratio
at nucleation therefore does not match it during the subsequent
collision stage. The collision-spectrum scaling
$\Omega_{\rm GW,pk}\propto(|H_*|R_*)^2
(\Delta V/\rho_{\rm rad,*})^2$~\cite{Cutting2018,Bian:2025twi}, where
$\Omega_{\rm GW,pk}$ is the peak value of the
GW energy spectrum at production,
and $H_*$ and $\rho_{\rm rad,*}$ are the Hubble parameter
and radiation energy density at the characteristic production
epoch, gives $\Omega_{\rm GW,pk}\propto a_*^4R_*^2$
in radiation domination
\begin{equation}
 \frac{A_{\mathrm e}}{A_{\mathrm c}}
 \sim
 \left(\frac{a_{*,\mathrm e}}{a_{*,\mathrm c}}\right)^4
 \left(\frac{R_{*,\mathrm e}}{R_{*,\mathrm c}}\right)^2
 \simeq4.9.
 \label{eq:relative_amplitude_scaling}
\end{equation}
This estimate is close to the measured amplitude ratio, $5.1$. The role of the evolving vacuum-to-radiation energy
ratio is also emphasized in expanding-background calculations
of bubble-collision spectra~\cite{Yamada2026}.
To our knowledge, this is the first study of
GW production from an FOPT
in a radiation-dominated contracting universe.

\subsection{\texorpdfstring{Propagation through the bounce}{Propagation through the bounce}}

To describe how the bounce phase reshapes the GW energy spectrum, we write the
source-free tensor equation~\eqref{eq:transfer} as
\begin{equation}
 \mu_k''+\bigl[k^2-U(\eta)\bigr]\mu_k=0,
 \qquad U(\eta)\equiv\frac{a''}{a}.
 \label{eq:tensor_effective_potential}
\end{equation}
The effective potential reads $U(\eta)=2/(\eta_b^2+\eta^2)$ during the bounce phase of
Eq.~\eqref{eq:background} and vanishes during the radiation-dominated eras. Its minimum and maximum values within
the bounce phase define two characteristic comoving wavenumbers,
\begin{equation}
 k_1=\sqrt{U(\eta_j^-)}
     =\frac{\sqrt{2}}{\eta_b\sqrt{1+q^2}},
 \qquad
 k_2=\sqrt{U(0)}=\frac{\sqrt{2}}{\eta_b},
 \label{eq:scales}
\end{equation}
where $U(\eta_j^-)\equiv\lim_{\eta\to\eta_j^-}U(\eta)$ is the value of the effective potential at the boundary of the bounce phase. For a given background, $k_1$ and $k_2$ are fixed.

Figure~\ref{fig:barrier} illustrates the evolution of the effective
potential relative to three representative comoving wavenumbers $k$. The shaded region in each panel indicates the regime $k^2-U<0$, where $\mu_k$ admits an exponentially growing solution.
For modes with $k<k_1$, the condition
$k^2-U<0$ holds throughout the bounce phase. For $k_1<k<k_2$,
the mode enters the growing regime between the two turning points $\eta=\pm\sqrt{2/k^2-\eta_b^2}$. For $k\gg k_2$, $k^{2}-U$ remains positive throughout the evolution and the potential produces only a small correction to free propagation.

The origin of the enhancement is particularly clear in
the long-wavelength limit. At $k=0$, the metric perturbation
satisfies $(a^2h')'=0$, giving
\begin{equation}
 h(\eta_f)=h(\eta_i)+a^2(\eta_i)h'(\eta_i)
 \int_{\eta_i}^{\eta_f}\frac{d\eta}{a^2(\eta)},
 \label{eq:long}
\end{equation}
where $\eta_i$ and $\eta_f$ are the initial and final conformal times of source-free
propagation. During radiation contraction, the two independent
solutions are a constant and a term proportional to $1/a$.
The latter grows toward the bounce, and the integral in
Eq.~\eqref{eq:long} gives its greatest weight to the epoch of
minimum scale factor. In the expanding radiation era the integral
approaches a constant, allowing the accumulated perturbation to
survive in the constant mode~\cite{Chowdhury2015}. 

We vary $(\eta_b\omega_*,q)$ while keeping $C=0.01\omega_*$ and the
extraction scale factors $a_{\mathrm{ext},\mathrm c}$ and
$a_{\mathrm{ext},\mathrm e}$ fixed. The parameter choices $(0.2,10)$,
$(2,10)$, and $(24,3.04)$ determine the values of $k_1$ and $k_2$, placing $k_{{\rm pk},\mathrm c}$ below,
between, and above them, respectively. Figure~\ref{fig:regimes}
compares the resulting spectra, where the
differences arise from propagation of the GWs generated during contraction.

As shown in Fig.~\ref{fig:regimes}, for $k_{{\rm pk},\mathrm c}<k_1<k_2$ (blue curves), the total spectrum is dominated by GWs generated in the contracting era and amplified during the bounce phase. The GW energy spectrum from bubble collisions is significantly reshaped by the amplification, evolving into a broad peak at a lower wavenumber. For $k_1<k_{{\rm pk},\mathrm c}<k_2$ (orange curves), the amplification factor is smaller than in the $k_{{\rm pk},\mathrm c}<k_1$ case and the high-wavenumber drop is steeper, because modes with larger $k$ spend less time in the growing regime, as illustrated in the middle panel of Fig.~\ref{fig:barrier}.

\begin{widefigurehere}
{\begin{figure*}[!t]
\centering
\includegraphics[width=.74\textwidth]{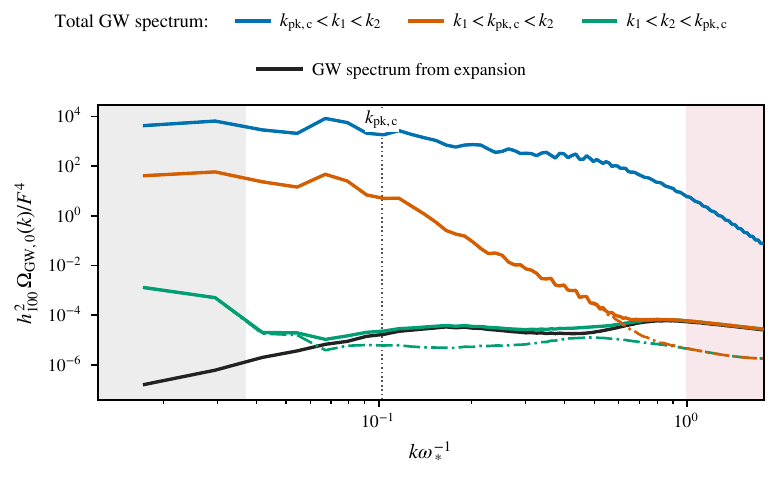}
\caption{Present-day GW energy spectra for identical FOPT sources and three
orderings of the collision-peak scale $k_{{\rm pk},\mathrm c}$ relative to the bounce scales $k_1$ and $k_2$. Colored solid
curves show the total spectrum, and matching dash-dotted curves show the GW
energy spectrum generated during contraction after propagation through the
bounce phase. The GW energy spectrum generated during expansion (black solid) is
common to all three backgrounds. The vertical dotted line marks the
common input collision peak $k_{{\rm pk},\mathrm c}$.}
\label{fig:regimes}
\end{figure*}}
\centering
\includegraphics[width=0.9\textwidth]{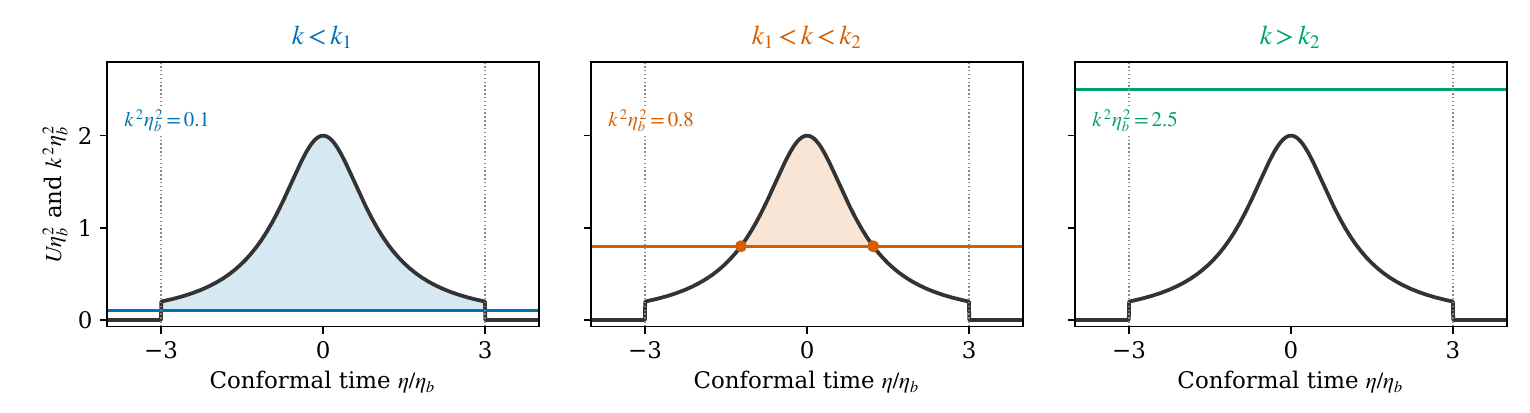}
\caption{Evolution of the effective potential $U=a''/a$ relative
to three representative tensor modes, shown for $q=3$.
Horizontal lines represent the fixed values of $k^2$ for modes
with $k<k_1$, $k_1<k<k_2$, and $k>k_2$, respectively.
Shading marks the nonoscillatory growing regions where $k^2-U<0$, while
crossings of $U$ and $k^2$ in the middle panel mark the turning points.
Vertical dotted lines denote the junction times, and
the potential vanishes during the radiation-dominated epochs.}
\label{fig:barrier}
\end{widefigurehere}

\begin{figure}[!htbp]
\centering
\includegraphics[width=\columnwidth]{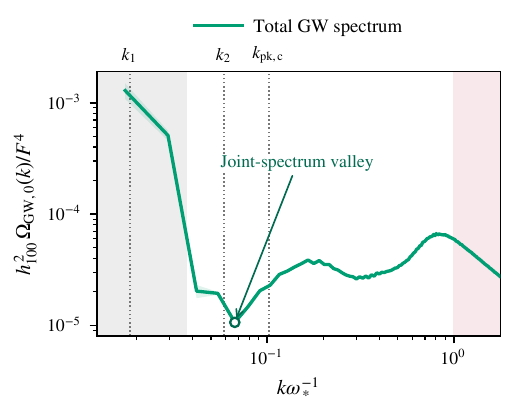}
\caption{Total present-day GW energy spectrum as a function of $k\omega_*^{-1}$ for
$k_1<k_2<k_{{\rm pk},\mathrm c}$, with the shaded band
showing one standard deviation across five realizations. The open
circle marks the valley, followed by a collision peak near
$k_{{\rm pk},\mathrm e}$. Vertical dotted lines mark the two bounce
scales $k_1$ and $k_2$ and the input collision peak $k_{{\rm pk},\mathrm c}$.}
\label{fig:valley}
\end{figure}

For $k_1<k_2<k_{{\rm pk},\mathrm c}$ (green curves in Fig.~\ref{fig:regimes}), only modes with $k\lesssim k_2$ are significantly amplified by the bounce phase, while modes near $k_{{\rm pk},\mathrm c}$ propagate almost unaffected. As shown in the enlarged view in Fig.~\ref{fig:valley}, the total GW energy spectrum drops steeply as the bounce amplification fades, reaches a valley just above $k_2$, and then rises to the expansion-dominated collision peak near $k_{{\rm pk},\mathrm e}$.

This valley forms where the falling contracting spectrum crosses the rising expanding spectrum, with its position depending on the bounce scales and the relative amplitudes of the two contributions. By contrast, in the $k_1<k_{{\rm pk},\mathrm c}<k_2$ case (orange curves in Fig.~\ref{fig:regimes}), the contracting contribution meets the expanding one near $k_2$ without forming a valley. In the deep infrared ($k\ll k_1$), the bounce amplification becomes independent of $k$, preserving the original infrared slope.

The backgrounds in Fig.~\ref{fig:regimes} differ in both the
junction scale factor $a_j$ and the minimum scale factor $a_b$. To examine
the dependence on the compression depth $D$ at fixed junction conditions, we now keep
$a_j=0.0606$, $C=0.01\omega_*$, and the extraction scale factors
$a_{\mathrm{ext},\mathrm c}$ and $a_{\mathrm{ext},\mathrm e}$ fixed
while varying $a_b$. All backgrounds then share the same radiation
density and Hubble-parameter magnitude at entry into and exit from the bounce phase, as well
as the same conformal-time intervals during the radiation-dominated epochs.
The common input tensor states therefore reach the bounce
phase with identical oscillation phases for each $k$. The right panel of
Fig.~\ref{fig:background} illustrates this family of backgrounds.

We take a reference minimum scale factor $a_{b,\mathrm{ref}}=6\times10^{-4}$,
corresponding to $D_{\mathrm{ref}}=a_j/a_{b,\mathrm{ref}}=101$, and
vary $D/D_{\mathrm{ref}}$ from $1/4$ to $4$ across five bounce backgrounds. From Eqs.~\eqref{eq:matching} and \eqref{eq:scales}, the two characteristic scales are
\begin{equation}
 k_1^2=\frac{C^2}{2a_j(a_j-a_b)},\qquad
 k_2^2=\frac{C^2}{2a_b(a_j-a_b)}.
 \label{eq:depth-scales}
\end{equation}
Since $a_b\ll a_j$ throughout the scan, $k_1$ varies
only from $0.117\,\omega_*$ to $0.119\,\omega_*$, whereas $k_2$ increases
from $0.598\,\omega_*$ in the shallowest bounce to $2.35\,\omega_*$ in the deepest.
The input collision peak from contraction,
$k_{{\rm pk},\mathrm c}\simeq0.102\,\omega_*$, therefore satisfies
$k_{{\rm pk},\mathrm c}<k_1<k_2$ in all five backgrounds, so
modes near this peak remain in the nonoscillatory growing regime
throughout the bounce phase.

\begin{figure}[!htbp]
\centering
\includegraphics[width=\columnwidth]{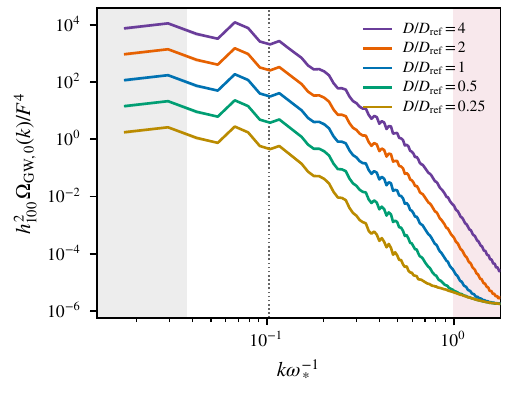}
\caption{Present-day GW energy spectra from contraction after propagation
through the bounce phase for five compression depths $D$ at fixed $C=0.01\omega_*$ and
$a_j=0.0606$. Curves show the five-realization means, with shaded
bands indicating one standard deviation. The vertical dotted line
marks the common input collision peak $k_{{\rm pk},\mathrm c}$.
All five backgrounds satisfy $k_{{\rm pk},\mathrm c}<k_1<k_2$.}
\label{fig:depth-spectrum}
\end{figure}

Figure~\ref{fig:depth-spectrum} shows that increasing the compression depth $D$
strongly enhances the GW energy spectrum from contraction even though the scale ordering
$k_{{\rm pk},\mathrm c}<k_1<k_2$ remains unchanged. Integrating
the mean GW energy spectra from contraction after the bounce over
$3(2\pi/L)\leq k<\omega_*$, with each bin weighted by $\Delta\ln k$, gives an increase by a factor
of $4.41\times10^3$ as $D$ increases by a factor of $16$ from the shallowest to the deepest bounce.
Thus, knowing only the qualitative ordering $k_{{\rm pk},\mathrm c}<k_1<k_2$ does not fix the amplification, which depends strongly on the compression depth $D=(k_2/k_1)^2$.

This strong dependence follows directly from the long-wavelength limit. The
bounce phase contributes
\begin{equation}
 \int_{-\eta_j}^{\eta_j}\frac{d\eta}{a^2(\eta)}
 =\frac{\eta_b}{a_b^2}
 \left(\arctan q+\frac{q}{1+q^2}\right)
 \label{eq:depth-integral}
\end{equation}
to the integral in Eq.~\eqref{eq:long}. At fixed $C$ and $a_j$ with $a_b\ll a_j$,
Eq.~\eqref{eq:matching} gives $\eta_b\propto a_b^{1/2}$, so this integral scales as $\eta_b/a_b^2\propto a_b^{-3/2}\propto D^{3/2}$.
Since the GW energy spectrum scales as $|h|^2$, the long-wavelength spectrum grows approximately as $D^3$, which yields $16^3\simeq4.1\times10^3$ across our depth scan and accounts for most of the measured enhancement. At finite
wavenumbers, the increase in $k_2\propto D^{1/2}$ also allows higher-$k$ modes
to enter the nonoscillatory growing regime around the bounce, extending the amplified band to higher $k$.
While deeper bounces keep the amplified contracting spectrum orders of magnitude above the expanding one across the entire displayed band, for the shallowest bounce the high-$k$ tail ($k\gtrsim k_2$) drops to a level comparable to the fixed GW energy spectrum from expansion.

\section{\texorpdfstring{\NoCaseChange{DISCUSSION AND CONCLUSIONS}}{Discussion and conclusions}}
\label{sec:discussion}

In this work, we have studied GWs produced by an inverse FOPT triggered by rising temperature during the contracting phase of a nonsingular bouncing universe, which is naturally followed by a direct FOPT during cooling in the expanding phase. Using lattice simulations with identical FOPT parameters, we compared the effects of contracting and expanding backgrounds on FOPT dynamics and GW generation. Compared with expansion, contraction reduces the comoving bubble nucleation rate and causes the vacuum-to-radiation energy ratio to decrease during the FOPT, resulting in fewer nucleated bubbles, a larger comoving bubble separation, and a collision peak with a lower wavenumber and a smaller spectral amplitude.

We further analyzed the evolution of GWs during subsequent propagation, particularly as the GWs generated during contraction traverse the bounce phase. Modes with wavenumbers below the two characteristic bounce scales $k_1$ and $k_2$ (determined respectively by the minimum and maximum of the effective potential $U=a''/a$ during the bounce phase) enter a nonoscillatory growing regime and experience substantial amplification. Depending on the position of the collision peak $k_{{\rm pk},\mathrm c}$ relative to $k_1$ and $k_2$, this amplification reshapes the spectrum to different extents and imprints additional spectral breaks. In particular, when $k_1<k_2<k_{{\rm pk},\mathrm c}$, superposing the amplified contracting spectrum with the expanding spectrum can produce a distinct valley in the total present-day GW energy spectrum. The amplification strength depends strongly on the compression depth $D=a_j/a_b$, scaling approximately as $D^3$ in the long-wavelength limit and increasing by orders of magnitude for deeper bounces even when the ordering $k_{{\rm pk},\mathrm c}<k_1<k_2$ remains unchanged. Our findings demonstrate that such characteristic features in the GW energy spectrum provide a novel avenue to probe and test bouncing cosmologies and the evolution of the very early Universe.

These FOPT signatures naturally complement primordial tensor predictions in quantum and scalar-field bounce models~\cite{Peter2006,WilsonEwing2013,Raveendran2018,QiuZhu2025EkpyroticPTA,Zhu2021DHOSTPerturbations}. While primordial tensor perturbations are primarily constrained on large scales by cosmic microwave background observations, FOPT-induced GWs carry direct small-scale imprints of the bounce dynamics, including the characteristic scales $k_1$ and $k_2$, spectral breaks, and a possible valley. In particular, within the quadratic bounce background, Eqs.~\eqref{eq:compression-depth} and \eqref{eq:scales} give $D=(k_2/k_1)^2$, so measuring both characteristic scales would determine the compression depth independently of the overall redshift, while their absolute frequencies would constrain the bounce time scales once the thermal history is specified. Combining such small-scale FOPT GW observations and existing GW bounds~\cite{Yu:2022xdw} with large-scale cosmic microwave background constraints therefore opens a multi-scale window to break parameter degeneracies and distinguish among competing bouncing scenarios.

Although our benchmark potentials and matched nucleation histories are designed to isolate the effects of spacetime background evolution, the underlying mechanisms, namely the background-induced modification of FOPT dynamics controlled by $|H_n|/\beta$~\cite{Zhong2022,Yamada2026,Cai:2018teh} and the bounce-driven amplification and spectral reshaping of contraction-era GWs, are generic and expected to persist across a broad class of models. Extending this framework to concrete particle-physics thermal models, where heating and cooling FOPTs can naturally exhibit distinct temperatures, strengths, and nucleation histories~\cite{BuenAbad2023,BarniTesi2026}, will further enrich the predicted spectral shapes and relative amplitudes~\cite{Cai:2017tmh,Cai:2022bcf,Zhu:2025pht,Liu:2025ipj,Liu:2026ask}. Incorporating acoustic GW production from a dynamical plasma~\cite{Hindmarsh2014,Hindmarsh2015,Wang:2022lyd} together with model-specific bounce dynamics will provide an even more comprehensive theoretical template for future GW searches for the very early Universe.

\section*{Acknowledgments}
This work is supported by the National Natural Science Foundation of China under Grants No.12622503, No. 12235019 and No. 12475067.

\appendix
\section{Tensor transfer and spectral normalization}
\label{app:transfer}

\subsection{Transfer of the tensor state}
For each tensor component we use the state vector $\boldsymbol y_k=(\mu_k,\mu_k')^{\mathrm T}$, with $\mu_k=ah_k$ and $\mu_k'=a'h_k+ah_k'$. Propagation through a radiation interval of conformal duration $\Delta\eta$ is given by
\begin{equation}
 \mathbf R_k(\Delta\eta)=
 \begin{pmatrix}
 \cos(k\Delta\eta)&\sin(k\Delta\eta)/k\\
 -k\sin(k\Delta\eta)&\cos(k\Delta\eta)
 \end{pmatrix}.
 \label{eq:rad-matrix}
\end{equation}
At $k=0$ the upper-right entry is $\Delta\eta$ and the diagonal entries are unity. We construct the bounce-phase transfer matrix $\mathbf B_k$ by integrating Eq.~\eqref{eq:transfer} from $-\eta_j$ to $+\eta_j$ with the two unit basis vectors as initial conditions. The complete transfer is
\begin{equation}
 \mathbf M_k=
 \mathbf R_k(\eta_f-\eta_j)\,
 \mathbf B_k\,
 \mathbf R_k(-\eta_j-\eta_i).
 \label{eq:full-matrix}
\end{equation}
For the GWs generated during contraction, the transfer
ends at the radiation surface with scale factor
$a_{\mathrm{ext},\mathrm e}$, where the GW energy spectrum from expansion
is extracted. The endpoint times are
\begin{equation*}
 \begin{aligned}
 \eta_i&=-\eta_j-\frac{a_{\mathrm{ext},\mathrm c}-a_j}{C},\\
 \eta_f&=\eta_j+\frac{a_{\mathrm{ext},\mathrm e}-a_j}{C}.
 \end{aligned}
\end{equation*} The matching conditions make $a$, $a'$, $h_k$ and $h_k'$ continuous. Each background therefore has a well-defined transfer between its own endpoint times.

The transfer is real and depends on the magnitude of the comoving wavevector. At each distinct lattice radius $k=(2\pi/L)\sqrt{n_x^2+n_y^2+n_z^2}$, we retain the real symmetric matrix
\begin{equation}
 \boldsymbol\Sigma_k=\sum_{|\boldsymbol k|=k,\,A}w_{\boldsymbol k,A}
 \operatorname{Re}\!\left[
 \boldsymbol y_{\boldsymbol k,A}\boldsymbol y_{\boldsymbol k,A}^{\dagger}
 \right].
\end{equation}
The index $A$ runs over the six independent tensor components. Each summand contains $|\mu_A|^2$, $|\mu_A^{\prime}|^2$ and their real cross term. The weights include the tensor contraction and the multiplicity of modes in a real Fourier transform. The final matrix is $\boldsymbol\Sigma_{k,f}=\mathbf M_k\boldsymbol\Sigma_{k,i}\mathbf M_k^{\mathrm T}$. This propagates the amplitude, derivative and their correlation before combining neighboring radii into plotting bins.

For the analytic $k=0$ check we use Eq.~\eqref{eq:long} together with $h_f'=a_{\mathrm{ext},\mathrm c}^{2}h_i'/a_{\mathrm{ext},\mathrm e}^{2}$. The contributions of the two radiation intervals to its integral are
\begin{equation}
 \mathcal I_{\rm rad}
 =\frac{1}{C}\left(\frac{2}{a_j}-\frac{1}{a_{\mathrm{ext},\mathrm c}}-\frac{1}{a_{\mathrm{ext},\mathrm e}}\right).
\end{equation}
The bounce-phase contribution is the integral given in Eq.~\eqref{eq:depth-integral}. For the eight backgrounds shown in the results, tightening the integration tolerances, comparison with the analytic zero mode, and independent integration of the equation for $h_k$ test the numerical transfer. The relative discrepancies in these checks are below $1.2\times10^{-9}$. The radiation oscillator energy is conserved to better than $1.4\times10^{-14}$ in the corresponding diagnostic integrations.

\subsection{Radiation-era and present-day GW energy spectra}
We normalize the forward Fourier transform by $N^{-3}$, where $N=512$ is the number of lattice sites along each spatial direction, so that mode sums give spatial mean squares. Off-diagonal tensor components carry weight two, and diagonal components carry weight one. The multiplicity for a real transform is two except on the stored $n_z=0$ and Nyquist planes, where it is one. The transverse-traceless projection uses the central-difference derivative of the lattice calculation~\cite{Figueroa2011}. Continuum $k$ enters the subsequent transfer equation. The high-wavenumber shading in the figures marks $k\Delta x\geq1$.

Define $\kappa=k\omega_*^{-1}$, $\xi=\omega_*\eta$, $c=C\omega_*^{-1}$ and the normalized variables
\begin{equation}
 \widehat\mu=\frac{ah}{F^2},\qquad
 \widehat v=\frac{d\widehat\mu}{d\xi}.
\end{equation}
The conserved energy of a radiation-era mode is
\begin{equation*}
 E_{\boldsymbol\kappa,A}=|\widehat v_{\boldsymbol\kappa,A}|^2+
 \kappa^2|\widehat\mu_{\boldsymbol\kappa,A}|^2.
\end{equation*} At late times, when $k\gg\mathcal H$, oscillation averaging gives $\langle|h'|^2\rangle\simeq(|\mu'|^2+k^2|\mu|^2)/(2a^2)$. Combining this relation with $\rho_c=3\overline M_{\rm Pl}^{2}C^2/a^4$ yields the GW energy spectrum in bin $b$,
\begin{equation}
 \frac{\Omega_{{\rm GW},{\rm rad},b}}{F^4}
 =\frac{1}{24c^2\Delta\ln\kappa_b}
 \sum_{\boldsymbol\kappa\in b,\,A}w_{\boldsymbol\kappa,A}\,E_{\boldsymbol\kappa,A}.
 \label{eq:bin-energy}
\end{equation}
The bin index is $b=\lfloor\sqrt{n_x^2+n_y^2+n_z^2}\rfloor$ and $\Delta\ln\kappa_b=\ln[(b+1)/b]$, retaining complete spherical shells with $0<k<\pi/\Delta x$. The plotted coordinate is the weighted mean wavenumber in a bin. A band-integrated energy is the sum of the spectral density times $\Delta\ln\kappa_b$.
We evaluate this spectrum for each realization before
forming the ensemble mean and sample standard deviation.

For the conversion to physical units, $T_n$ denotes
the temperature of the reference radiation bath at $a_n=1$.
The quantities $g_{*,\rho}$ and $g_{*,s}$ count the effective
relativistic degrees of freedom in the energy and entropy
densities, respectively.
Entropy conservation gives $T_n a_n g_{*,s,n}^{1/3}=T_{\gamma0}a_0g_{*,s,0}^{1/3}$, where $T_{\gamma0}$ and $a_0$ are the present photon temperature and scale factor. The present energy density is therefore
\begin{align}
 h_{100}^{2}\Omega_{{\rm GW},0,b}
 &=\mathcal R\,\Omega_{{\rm GW},{\rm rad},b},\\
 \mathcal R&=
 \frac{\pi^2 g_{*,\rho,n}T_{\gamma0}^{4}}
 {90\overline M_{\rm Pl}^{2}H_{100}^{2}}
 \left(\frac{g_{*,s,0}}{g_{*,s,n}}\right)^{4/3},
 \label{eq:redshift-factor}
\end{align}
where $H_{100}=100\,\mathrm{km\,s^{-1}\,Mpc^{-1}}$. With $T_{\gamma0}=2.7255\,\mathrm K$, $g_{*,s,0}=43/11$ and $g_{*,\rho,n}=g_{*,s,n}=106.75$, we obtain $\mathcal R=1.6055\times10^{-5}$. The physical scale follows from
\begin{equation}
 \frac{T_n}{\overline M_{\rm Pl}}
 =\left(\frac{90}{\pi^2g_{*,\rho,n}}\right)^{1/4}\sqrt{cW},
 \qquad W=\frac{\omega_*}{\overline M_{\rm Pl}} .
\end{equation}
Together with $k_0=k/a_0$ and the amplitude factor $F^4$, this fixes the conversion of every spectrum in the main text to physical units.

\section{FOPT completion and extraction time}
\label{app:extraction}

We monitor the instantaneous volume fractions
\begin{align}
 f_{\rm tar}^{\rm inv}(\tau)
 &=N^{-3}\sum_{\boldsymbol x}\boldsymbol 1[\phi(\boldsymbol x,\tau)<f_*/2],\nonumber\\
 f_{\rm tar}^{\rm dir}(\tau)
 &=N^{-3}\sum_{\boldsymbol x}\boldsymbol 1[\phi(\boldsymbol x,\tau)>f_*/2],
 \label{eq:target-fraction}
\end{align}
where $\tau=\tau_{\rm sim}$ in this appendix, and
$\boldsymbol 1[P]$ equals one if $P$ is true and zero otherwise.
The phase fractions are recorded at intervals
$\Delta\tau=0.5$. In all five realizations, the first recorded
crossing of $f_{\rm tar}=0.99$ occurs at $\tau=26.0$ during
contraction and $25.5$ during expansion. Linear interpolation
between the two outputs bracketing each crossing gives
$25.88\pm0.03$ and $25.41\pm0.01$, respectively, which are the
ensemble means and sample standard deviations quoted in the
main text. The quoted scatter does not include interpolation
uncertainty. Bubble counts and mean separations are evaluated
at the first recorded crossing.
The tensor states used in the main text include the continued
scalar-field evolution up to $\tau=64$.

For an extraction-time diagnostic, we use one
realization in each case and compare nine tensor samples
at $\tau=56,57,\ldots,64$. Each sample is first propagated freely to the corresponding case's $\tau=64$ endpoint using the leapfrog radiation propagator and the lattice dispersion relation
\begin{equation}
 k_{\rm lat}^2=\frac{4}{\Delta x^2}\sum_{i=1}^{3}
 \sin^2\!\left(\frac{k_i\Delta x}{2}\right).
\end{equation}
For this diagnostic we retain direction-resolved covariances of $(h,p)$, where $p=a^2h'$. We then form the radiation oscillator-average spectrum $S_b(\tau)$ at the common endpoint. This comparison removes the background evolution between the sampled times.

For each case $s=\mathrm c,\mathrm e$, let
$k_{{\rm diag},s}$ denote the wavenumber at the maximum of the
final diagnostic spectrum in $3(2\pi/L)\leq k<\omega_*$. The comparison band
$\mathcal B$ has edges $k_{{\rm diag},s}/1.1$ and
$1.1k_{{\rm diag},s}$. Define
\begin{align}
 I(\tau)&=\sum_{b\in\mathcal B}S_b(\tau)\Delta\ln k_b,\nonumber\\
 \delta_I(\tau)&=\left|\frac{I(\tau)}{I(64)}-1\right|,\nonumber\\
 \delta_S(\tau)&=\sum_{b\in\mathcal B}
 \left|\frac{S_b(\tau)}{I(\tau)}-
       \frac{S_b(64)}{I(64)}\right|\Delta\ln k_b .
 \label{eq:late-diagnostics}
\end{align}
The online diagnostic uses nearest-integer shells and
$\Delta\ln k_b\simeq1/b$.
The selected maxima are at
$k_{{\rm diag},\mathrm c}=0.4666\,\omega_*$ and
$k_{{\rm diag},\mathrm e}=0.8346\,\omega_*$, in the
higher-wavenumber part of the spectrum rather than at the fitted
collision peaks $k_{{\rm pk},s}$.
Equation~\eqref{eq:bin-energy} specifies the separate binning used
for the main spectra.

\begin{table}[!htbp]
\caption{Largest changes relative to the $\tau=64$ spectrum among
the nine samples at $56\leq\tau\leq64$.
The diagnostic uses one realization in each
case and windows centered on $k_{{\rm diag},s}$ with
half-width factor 1.1.}
\label{tab:late}
\begin{ruledtabular}
\begin{tabular}{lcc}
Case&$\max\delta_I$&$\max\delta_S$\\
Contraction&$6.91\%$&$1.10\%$\\
Expansion&$9.00\%$&$1.21\%$
\end{tabular}
\end{ruledtabular}
\end{table}
Table~\ref{tab:late} quantifies the residual change in yield and
normalized shape over this interval in the
selected higher-wavenumber windows. These values do not measure
the extraction-time dependence of the fitted collision peaks or
the scatter among the five realizations.
Each realization supplies its $\tau=64$ tensor
state to every background comparison. Phase completion is
recorded by Eq.~\eqref{eq:target-fraction}, and the tensor
extraction time specifies how much subsequent field evolution
contributes to that state.

\bibliography{references}

@article{Cutting2018,
  author = {Cutting, D. and Hindmarsh, M. and Weir, D. J.},
  title = {{Gravitational waves from vacuum first-order phase transitions: From the envelope to the lattice}},
  journal = {Phys. Rev. D},
  volume = {97},
  pages = {123513},
  year = {2018},
  doi = {10.1103/PhysRevD.97.123513},
}

@article{Hindmarsh2014,
  author = {Hindmarsh, M. and Huber, S. J. and Rummukainen, K. and Weir, D. J.},
  title = {{Gravitational waves from the sound of a first order phase transition}},
  journal = {Phys. Rev. Lett.},
  volume = {112},
  pages = {041301},
  year = {2014},
  doi = {10.1103/PhysRevLett.112.041301},
}

@article{Zhong2022,
  author = {Zhong, H. and Gong, B. and Qiu, T.},
  title = {{Gravitational waves from bubble collisions in FLRW spacetime}},
  journal = {J. High Energy Phys.},
  volume = {2022},
  number = {02},
  pages = {077},
  year = {2022},
  doi = {10.1007/JHEP02(2022)077},
}

@article{Yamada2026,
  author = {Yamada, M.},
  title = {{Analytic derivation of the GW spectrum from bubble collisions in an FLRW universe}},
  journal = {Phys. Rev. D},
  volume = {113},
  pages = {023517},
  year = {2026},
  doi = {10.1103/p5h3-zrsx},
}

@article{Peter2002,
  author = {Peter, P. and Pinto-Neto, N.},
  title = {{Primordial perturbations in a nonsingular bouncing universe model}},
  journal = {Phys. Rev. D},
  volume = {66},
  pages = {063509},
  year = {2002},
  doi = {10.1103/PhysRevD.66.063509},
}

@article{Barboza2020,
  author = {Barboza, L. N. and Graef, L. L. and Ramos, R. O.},
  title = {{Warm bounce in loop quantum cosmology and the prediction for the duration of inflation}},
  journal = {Phys. Rev. D},
  volume = {102},
  pages = {103521},
  year = {2020},
  doi = {10.1103/PhysRevD.102.103521},
}

@article{Peter2006,
  author = {Peter, P. and Pinho, E. J. C. and Pinto-Neto, N.},
  title = {{Gravitational wave background in perfect fluid quantum cosmologies}},
  journal = {Phys. Rev. D},
  volume = {73},
  pages = {104017},
  year = {2006},
  doi = {10.1103/PhysRevD.73.104017},
}

@article{Chowdhury2015,
  author = {Chowdhury, D. and Sreenath, V. and Sriramkumar, L.},
  title = {{The tensor bi-spectrum in a matter bounce}},
  journal = {J. Cosmol. Astropart. Phys.},
  volume = {2015},
  number = {11},
  pages = {002},
  year = {2015},
  doi = {10.1088/1475-7516/2015/11/002},
}

@article{BuenAbad2023,
  author = {Buen-Abad, M. A. and Chang, J. H. and Hook, A.},
  title = {{Gravitational wave signatures from reheating}},
  journal = {Phys. Rev. D},
  volume = {108},
  pages = {036006},
  year = {2023},
  doi = {10.1103/PhysRevD.108.036006},
}

@article{BarniTesi2026,
  author = {Barni, G. and Tesi, A.},
  title = {{Super-heated first order phase transitions}},
  journal = {J. High Energy Phys.},
  volume = {2026},
  number = {03},
  pages = {188},
  year = {2026},
  doi = {10.1007/JHEP03(2026)188},
}

@article{Barni2024,
  author = {Barni, G. and Blasi, S. and Vanvlasselaer, M.},
  title = {{The hydrodynamics of inverse phase transitions}},
  journal = {J. Cosmol. Astropart. Phys.},
  volume = {2024},
  number = {10},
  pages = {042},
  year = {2024},
  doi = {10.1088/1475-7516/2024/10/042},
}

@article{CosmoLattice,
  author = {Figueroa, D. G. and Florio, A. and Torrenti, F. and Valkenburg, W.},
  title = {{CosmoLattice: A modern code for lattice simulations of scalar and gauge field dynamics in an expanding universe}},
  journal = {Comput. Phys. Commun.},
  volume = {283},
  pages = {108586},
  year = {2023},
  doi = {10.1016/j.cpc.2022.108586},
}

@article{Kosowsky1992,
 author={Kosowsky, Arthur and Turner, Michael S. and Watkins, Richard},
 title={{Gravitational radiation from colliding vacuum bubbles}},
 journal={Phys. Rev. D}, volume={45}, pages={4514--4535}, year={1992},
 doi={10.1103/PhysRevD.45.4514}
}

@article{KosowskyTurner1993,
 author={Kosowsky, Arthur and Turner, Michael S.},
 title={{Gravitational radiation from colliding vacuum bubbles: Envelope approximation to many-bubble collisions}},
 journal={Phys. Rev. D}, volume={47}, pages={4372--4391}, year={1993},
 doi={10.1103/PhysRevD.47.4372}, eprint={astro-ph/9211004}, archivePrefix={arXiv}
}

@article{Kamionkowski1994,
 author={Kamionkowski, Marc and Kosowsky, Arthur and Turner, Michael S.},
 title={{Gravitational radiation from first-order phase transitions}},
 journal={Phys. Rev. D}, volume={49}, pages={2837--2851}, year={1994},
 doi={10.1103/PhysRevD.49.2837}, eprint={astro-ph/9310044}, archivePrefix={arXiv}
}

@article{HuberKonstandin2008,
 author={Huber, Stephan J. and Konstandin, Thomas},
 title={{Gravitational wave production by collisions: More bubbles}},
 journal={J. Cosmol. Astropart. Phys.}, volume={2008}, number={09}, pages={022}, year={2008},
 doi={10.1088/1475-7516/2008/09/022}, eprint={0806.1828}, archivePrefix={arXiv}, primaryClass={hep-ph}
}

@article{JinnoTakimoto2017,
 author={Jinno, Ryusuke and Takimoto, Masahiro},
 title={{Gravitational waves from bubble collisions: Analytic derivation}},
 journal={Phys. Rev. D}, volume={95}, pages={024009}, year={2017},
 doi={10.1103/PhysRevD.95.024009}, eprint={1605.01403}, archivePrefix={arXiv}, primaryClass={astro-ph.CO}
}

@article{Cutting2021,
 author={Cutting, Daniel and {Granados Escartin}, Elba and Hindmarsh, Mark and Weir, David J.},
 title={{Gravitational waves from vacuum first-order phase transitions. II. From thin to thick walls}},
 journal={Phys. Rev. D}, volume={103}, pages={023531}, year={2021},
 doi={10.1103/PhysRevD.103.023531}, eprint={2005.13537}, archivePrefix={arXiv}, primaryClass={astro-ph.CO}
}

@article{Hindmarsh2015,
 author={Hindmarsh, Mark and Huber, Stephan J. and Rummukainen, Kari and Weir, David J.},
 title={{Numerical simulations of acoustically generated gravitational waves at a first order phase transition}},
 journal={Phys. Rev. D}, volume={92}, pages={123009}, year={2015},
 doi={10.1103/PhysRevD.92.123009}, eprint={1504.03291}, archivePrefix={arXiv}, primaryClass={astro-ph.CO}
}

@article{Hindmarsh2017,
 author={Hindmarsh, Mark and Huber, Stephan J. and Rummukainen, Kari and Weir, David J.},
 title={{Shape of the acoustic gravitational wave power spectrum from a first order phase transition}},
 journal={Phys. Rev. D}, volume={96}, pages={103520}, year={2017},
 doi={10.1103/PhysRevD.96.103520}, eprint={1704.05871}, archivePrefix={arXiv}, primaryClass={astro-ph.CO},
 note={Erratum, Phys. Rev. D 101, 089902 (2020)}
}

@article{Turner1992,
 author={Turner, Michael S. and Weinberg, Erick J. and Widrow, Lawrence M.},
 title={{Bubble nucleation in first-order inflation and other cosmological phase transitions}},
 journal={Phys. Rev. D}, volume={46}, pages={2384}, year={1992},
 doi={10.1103/PhysRevD.46.2384}
}

@article{Coleman1977,
 author={Coleman, Sidney}, title={{Fate of the false vacuum: Semiclassical theory}},
 journal={Phys. Rev. D}, volume={15}, pages={2929}, year={1977},
 doi={10.1103/PhysRevD.15.2929}, note={Erratum, Phys. Rev. D 16, 1248 (1977)}
}

@article{Linde1983,
 author={Linde, A. D.}, title={{Decay of the false vacuum at finite temperature}},
 journal={Nucl. Phys. B}, volume={216}, pages={421--445}, year={1983},
 doi={10.1016/0550-3213(83)90293-6}, note={Erratum, Nucl. Phys. B 223, 544 (1983)}
}

@article{CaiEassonBrandenberger2012,
  author = {Cai, Yi-Fu and Easson, Damien A. and Brandenberger, Robert},
  title = {{Towards a nonsingular bouncing cosmology}},
  journal = {J. Cosmol. Astropart. Phys.},
  volume = {2012},
  number = {08},
  pages = {020},
  year = {2012},
  doi = {10.1088/1475-7516/2012/08/020},
  eprint = {1206.2382},
  archivePrefix = {arXiv},
  primaryClass = {hep-th}
}

@article{Ashtekar2006,
  author = {Ashtekar, Abhay and Pawlowski, Tomasz and Singh, Parampreet},
  title = {{Quantum nature of the big bang: Improved dynamics}},
  journal = {Phys. Rev. D},
  volume = {74},
  pages = {084003},
  year = {2006},
  doi = {10.1103/PhysRevD.74.084003},
  eprint = {gr-qc/0607039},
  archivePrefix = {arXiv}
}

@article{Molinari2024,
  author = {Molinari, Piero A. P. and Delgado, Paola C. M. and Pinheiro, Rodrigo F. and Pinto-Neto, Nelson},
  title = {{Radiation-dominated bouncing model with slow contraction and inflation}},
  journal = {Phys. Rev. D},
  volume = {109},
  pages = {043531},
  year = {2024},
  doi = {10.1103/PhysRevD.109.043531},
  eprint = {2310.16250},
  archivePrefix = {arXiv},
  primaryClass = {gr-qc}
}

@article{WilsonEwing2013,
  author = {Wilson-Ewing, Edward},
  title = {{The matter bounce scenario in loop quantum cosmology}},
  journal = {J. Cosmol. Astropart. Phys.},
  volume = {2013},
  number = {03},
  pages = {026},
  year = {2013},
  doi = {10.1088/1475-7516/2013/03/026},
  eprint = {1211.6269},
  archivePrefix = {arXiv},
  primaryClass = {gr-qc}
}

@article{FinelliBrandenberger2002,
  author = {Finelli, Fabio and Brandenberger, Robert},
  title = {{Generation of a scale-invariant spectrum of adiabatic fluctuations in cosmological models with a contracting phase}},
  journal = {Phys. Rev. D},
  volume = {65},
  pages = {103522},
  year = {2002},
  doi = {10.1103/PhysRevD.65.103522},
  eprint = {hep-th/0112249},
  archivePrefix = {arXiv}
}

@article{DeruelleMukhanov1995,
  author = {Deruelle, Nathalie and Mukhanov, V. F.},
  title = {{On matching conditions for cosmological perturbations}},
  journal = {Phys. Rev. D},
  volume = {52},
  pages = {5549--5555},
  year = {1995},
  doi = {10.1103/PhysRevD.52.5549},
  eprint = {gr-qc/9503050},
  archivePrefix = {arXiv}
}

@article{Grishchuk1975,
  author = {Grishchuk, L. P.},
  title = {{Amplification of gravitational waves in an isotropic universe}},
  journal = {Sov. Phys. JETP},
  volume = {40},
  pages = {409--415},
  year = {1975},
  url = {https://jetp.ras.ru/cgi-bin/dn/e_040_03_0409.pdf}
}

@article{Figueroa2011,
  author = {Figueroa, Daniel G. and Garc{\'i}a-Bellido, Juan and Rajantie, Arttu},
  title = {{On the transverse-traceless projection in lattice simulations of gravitational wave production}},
  journal = {J. Cosmol. Astropart. Phys.},
  volume = {2011}, number = {11}, pages = {015}, year = {2011},
  doi = {10.1088/1475-7516/2011/11/015},
  eprint = {1110.0337}, archivePrefix = {arXiv}, primaryClass = {astro-ph.CO}
}

@article{Figueroa2021,
  author = {Figueroa, Daniel G. and Florio, Adrien and Torrenti, Francisco and Valkenburg, Wessel},
  title = {{The art of simulating the early Universe -- Part I}},
  journal = {J. Cosmol. Astropart. Phys.},
  volume = {2021}, number = {04}, pages = {035}, year = {2021},
  doi = {10.1088/1475-7516/2021/04/035},
  eprint = {2006.15122}, archivePrefix = {arXiv}, primaryClass = {astro-ph.CO}
}

@article{Dufaux2007,
  author = {Dufaux, Jean-Fran{\c c}ois and Bergman, Amanda and Felder, Gary and Kofman, Lev and Uzan, Jean-Philippe},
  title = {{Theory and numerics of gravitational waves from preheating after inflation}},
  journal = {Phys. Rev. D}, volume = {76}, pages = {123517}, year = {2007},
  doi = {10.1103/PhysRevD.76.123517},
  eprint = {0707.0875}, archivePrefix = {arXiv}, primaryClass = {astro-ph}
}

@article{GarciaBellido2008,
  author = {Garc{\'i}a-Bellido, Juan and Figueroa, Daniel G. and Sastre, Alfonso},
  title = {{Gravitational wave background from reheating after hybrid inflation}},
  journal = {Phys. Rev. D}, volume = {77}, pages = {043517}, year = {2008},
  doi = {10.1103/PhysRevD.77.043517},
  eprint = {0707.0839}, archivePrefix = {arXiv}, primaryClass = {hep-ph}
}

@article{Isaacson1968,
  author = {Isaacson, Richard A.},
  title = {{Gravitational Radiation in the Limit of High Frequency. II. Nonlinear Terms and the Effective Stress Tensor}},
  journal = {Phys. Rev.}, volume = {166}, pages = {1272--1280}, year = {1968},
  doi = {10.1103/PhysRev.166.1272}
}

@article{Watanabe2006,
  author = {Watanabe, Yuki and Komatsu, Eiichiro},
  title = {{Improved calculation of the primordial gravitational wave spectrum in the standard model}},
  journal = {Phys. Rev. D}, volume = {73}, pages = {123515}, year = {2006},
  doi = {10.1103/PhysRevD.73.123515},
  eprint = {astro-ph/0604176}, archivePrefix = {arXiv}
}

@article{Saikawa2018,
  author = {Saikawa, Ken'ichi and Shirai, Satoshi},
  title = {{Primordial gravitational waves, precisely: The role of thermodynamics in the Standard Model}},
  journal = {J. Cosmol. Astropart. Phys.},
  volume = {2018}, number = {05}, pages = {035}, year = {2018},
  doi = {10.1088/1475-7516/2018/05/035},
  eprint = {1803.01038}, archivePrefix = {arXiv}, primaryClass = {hep-ph}
}

@article{Caprini2009,
  author = {Caprini, Chiara and Durrer, Ruth and Konstandin, Thomas and Servant, G{\'e}raldine},
  title = {{General properties of the gravitational wave spectrum from phase transitions}},
  journal = {Phys. Rev. D}, volume = {79}, pages = {083519}, year = {2009},
  doi = {10.1103/PhysRevD.79.083519},
  eprint = {0901.1661}, archivePrefix = {arXiv}, primaryClass = {astro-ph.CO}
}

@article{Hook2021,
  author = {Hook, Anson and Marques-Tavares, Gustavo and Racco, Davide},
  title = {{Causal gravitational waves as a probe of free streaming particles and the expansion of the Universe}},
  journal = {J. High Energy Phys.},
  volume = {2021}, number = {02}, pages = {117}, year = {2021},
  doi = {10.1007/JHEP02(2021)117},
  eprint = {2010.03568}, archivePrefix = {arXiv}, primaryClass = {hep-ph}
}

@article{Finelli2008,
  author        = {Finelli, Fabio and Peter, Patrick and Pinto-Neto, Nelson},
  title         = {Spectra of primordial fluctuations in two-perfect-fluid regular bounces},
  journal       = {Phys. Rev. D},
  volume        = {77},
  pages         = {103508},
  year          = {2008},
  doi           = {10.1103/PhysRevD.77.103508},
  eprint        = {0709.3074},
  archivePrefix = {arXiv},
  primaryClass  = {gr-qc}
}

@article{Raveendran2018,
  author        = {Raveendran, Rathul Nath and Chowdhury, Debika
                   and Sriramkumar, L.},
  title         = {Viable tensor-to-scalar ratio in a symmetric matter bounce},
  journal       = {J. Cosmol. Astropart. Phys.},
  volume        = {2018},
  number        = {01},
  pages         = {030},
  year          = {2018},
  doi           = {10.1088/1475-7516/2018/01/030},
  eprint        = {1703.10061},
  archivePrefix = {arXiv},
  primaryClass  = {gr-qc}
}

@article{Guada2020,
    author = "Guada, Victor and Nemev\v{s}ek, Miha and Pintar, Matev\v{z}",
    title = "{FindBounce: Package for multi-field bounce actions}",
    eprint = "2002.00881",
    archivePrefix = "arXiv",
    primaryClass = "hep-ph",
    doi = "10.1016/j.cpc.2020.107480",
    journal = "Comput. Phys. Commun.",
    volume = "256",
    pages = "107480",
    year = "2020"
}

@article{Buchbinder2007,
  author = {Buchbinder, Evgeny I. and Khoury, Justin and Ovrut, Burt A.},
  title = {{New ekpyrotic cosmology}},
  journal = {Phys. Rev. D},
  volume = {76},
  pages = {123503},
  year = {2007},
  doi = {10.1103/PhysRevD.76.123503},
  eprint = {hep-th/0702154},
  archivePrefix = {arXiv},
  primaryClass = {hep-th}
}

@article{Koehn2014,
  author = {Koehn, Michael and Lehners, Jean-Luc and Ovrut, Burt A.},
  title = {{Cosmological super-bounce}},
  journal = {Phys. Rev. D},
  volume = {90},
  pages = {025005},
  year = {2014},
  doi = {10.1103/PhysRevD.90.025005},
  eprint = {1310.7577},
  archivePrefix = {arXiv},
  primaryClass = {hep-th}
}

@article{AshtekarPawlowskiSingh2006PRL,
  author = {Ashtekar, Abhay and Pawlowski, Tomasz and Singh, Parampreet},
  title = {{Quantum nature of the big bang}},
  journal = {Phys. Rev. Lett.},
  volume = {96},
  pages = {141301},
  year = {2006},
  doi = {10.1103/PhysRevLett.96.141301},
  eprint = {gr-qc/0602086},
  archivePrefix = {arXiv},
  primaryClass = {gr-qc}
}

@article{AshtekarCorichiSingh2008,
  author = {Ashtekar, Abhay and Corichi, Alejandro and Singh, Parampreet},
  title = {{Robustness of key features of loop quantum cosmology}},
  journal = {Phys. Rev. D},
  volume = {77},
  pages = {024046},
  year = {2008},
  doi = {10.1103/PhysRevD.77.024046},
  eprint = {0710.3565},
  archivePrefix = {arXiv},
  primaryClass = {gr-qc}
}

@article{Kim2015BubbleCollisions,
  author = {Kim, Dong-Hoon and Lee, Bum-Hoon and Lee, Wonwoo and Yang, Jongmann and Yeom, Dong-han},
  title = {{Gravitational waves from cosmic bubble collisions}},
  journal = {Eur. Phys. J. C},
  volume = {75},
  pages = {133},
  year = {2015},
  doi = {10.1140/epjc/s10052-015-3348-2},
  eprint = {1410.4648},
  archivePrefix = {arXiv},
  primaryClass = {gr-qc}
}

@article{YamadaMaximal2026,
  author = {Yamada, Masaki},
  title = {{Maximal GW amplitude from bubble collisions in supercooled phase transitions}},
  journal = {Phys. Lett. B},
  volume = {873},
  pages = {140157},
  year = {2026},
  doi = {10.1016/j.physletb.2026.140157},
  eprint = {2509.13402},
  archivePrefix = {arXiv},
  primaryClass = {gr-qc}
}

@article{Zou:2026wzi,
  author = {Zou, Jintao and Bian, Ligong and Wang, Shao-Jiang},
  title = {{Simulating first-order phase transition during inflation}},
  eprint = {2602.05501},
  archivePrefix = {arXiv},
  primaryClass = {hep-ph},
  doi = {10.1103/3hz7-n5t5},
  journal = {Phys.Rev.D},
  volume = {113},
  number = {12},
  pages = {123514},
  year = {2026}
}

@article{Wang:2025eee,
  author = {Wang, Jun-Chen and Wang, Shao-Jiang and Yuwen, Zi-Yan},
  title = {{Gravitational waves from vacuum bubbles: Ultraviolet dependence on wall thickness}},
  eprint = {2503.00939},
  archivePrefix = {arXiv},
  primaryClass = {gr-qc},
  doi = {10.1103/k47l-75v4},
  journal = {Phys.Rev.D},
  volume = {112},
  number = {1},
  pages = {016022},
  year = {2025}
}

@article{Cai:2023guc,
  author = {Cai, Rong-Gen and Wang, Shao-Jiang and Yuwen, Zi-Yan},
  title = {{Hydrodynamic sound shell model}},
  eprint = {2305.00074},
  archivePrefix = {arXiv},
  primaryClass = {gr-qc},
  doi = {10.1103/PhysRevD.108.L021502},
  journal = {Phys.Rev.D},
  volume = {108},
  number = {2},
  pages = {L021502},
  year = {2023}
}

@article{Yu:2022xdw,
  author = {Yu, Wang-Wei and Wang, Shao-Jiang},
  title = {{Searching for double-peak and doubly broken gravitational-wave spectra from Advanced LIGO-Virgo’s first three observing runs}},
  eprint = {2211.13111},
  archivePrefix = {arXiv},
  primaryClass = {gr-qc},
  doi = {10.1103/PhysRevD.108.063526},
  journal = {Phys.Rev.D},
  volume = {108},
  number = {6},
  pages = {063526},
  year = {2023}
}

@article{Wang:2022lyd,
  author = {Wang, Shao-Jiang and Yuwen, Zi-Yan},
  title = {{The energy budget of cosmological first-order phase transitions beyond the bag equation of state}},
  eprint = {2206.01148},
  archivePrefix = {arXiv},
  primaryClass = {hep-ph},
  doi = {10.1088/1475-7516/2022/10/047},
  journal = {JCAP},
  volume = {10},
  pages = {047},
  year = {2022}
}

@article{Cai:2022bcf,
  author = {Cai, Rong-Gen and Hashino, Katsuya and Wang, Shao-Jiang and Yu, Jiang-Hao},
  title = {{Gravitational waves from patterns of electroweak symmetry breaking: an effective perspective}},
  eprint = {2202.08295},
  archivePrefix = {arXiv},
  primaryClass = {hep-ph},
  doi = {10.1088/1572-9494/ad9c3d},
  journal = {Commun.Theor.Phys.},
  volume = {77},
  number = {5},
  pages = {055204},
  year = {2025}
}

@article{Cai:2018teh,
  author = {Cai, Rong-Gen and Wang, Shao-Jiang},
  title = {{Energy budget of cosmological first-order phase transition in FLRW background}},
  eprint = {1803.03002},
  archivePrefix = {arXiv},
  primaryClass = {gr-qc},
  doi = {10.1007/s11433-018-9216-7},
  journal = {Sci.China Phys.Mech.Astron.},
  volume = {61},
  pages = {080411},
  year = {2018}
}

@article{Cai:2017tmh,
  author = {Cai, Rong-Gen and Sasaki, Misao and Wang, Shao-Jiang},
  title = {{The gravitational waves from the first-order phase transition with a dimension-six operator}},
  eprint = {1707.03001},
  archivePrefix = {arXiv},
  primaryClass = {astro-ph.CO},
  doi = {10.1088/1475-7516/2017/08/004},
  journal = {JCAP},
  volume = {08},
  pages = {004},
  year = {2017}
}

@article{Li:2026hef,
  author = {Li, Yuan-Jie and Liu, Jing and Ning, Zhuan and Zeng, Xiang-Xi and Guo, Zong-Kuan},
  title = {{Scalar Perturbations and Induced Gravitational Waves from First-Order Phase Transitions in Lattice Simulations}},
  eprint = {2610.09325},
  archivePrefix = {arXiv},
  primaryClass = {astro-ph.CO},
  year = {2026}
}

@article{Zhu2026BounceEchoes,
  author = {Zhu, Mian and Cai, Yi-Fu},
  title = {Smoking-gun Signatures of Bounce Cosmology from Echoes of Relic Gravitational Waves},
  journal = {Astrophys.J.Lett.},
  volume = {1004},
  number = {2},
  pages = {L34},
  year = {2026},
  doi = {10.3847/2041-8213/ae6f10},
  eprint = {2603.13924},
  archivePrefix = {arXiv},
  primaryClass = {astro-ph.CO},
}

@article{CaiQiu2009LeeWick,
  author = {Cai, Yi-Fu and Qiu, Tao-tao and Brandenberger, Robert and Zhang, Xin-min},
  title = {A Nonsingular Cosmology with a Scale-Invariant Spectrum of Cosmological Perturbations from Lee-Wick Theory},
  journal = {Phys.Rev.D},
  volume = {80},
  pages = {023511},
  year = {2009},
  doi = {10.1103/PhysRevD.80.023511},
  eprint = {0810.4677},
  archivePrefix = {arXiv},
  primaryClass = {hep-th},
}

@article{Cai2013TwoFieldBounce,
  author = {Cai, Yi-Fu and McDonough, Evan and Duplessis, Francis and Brandenberger, Robert H.},
  title = {Two Field Matter Bounce Cosmology},
  journal = {JCAP},
  volume = {10},
  pages = {024},
  year = {2013},
  doi = {10.1088/1475-7516/2013/10/024},
  eprint = {1305.5259},
  archivePrefix = {arXiv},
  primaryClass = {hep-th},
}

@article{QiuZhu2025EkpyroticPTA,
  author = {Qiu, Taotao and Zhu, Mian},
  title = {Interpreting pulsar timing array data of gravitational waves with Ekpyrosis-bouncing cosmology},
  journal = {Phys.Rev.D},
  volume = {111},
  number = {4},
  pages = {043508},
  year = {2025},
  doi = {10.1103/PhysRevD.111.043508},
  eprint = {2408.06582},
  archivePrefix = {arXiv},
  primaryClass = {gr-qc},
}

@article{HuPaulQiu2024TensorBounce,
  author = {Hu, Kun and Paul, Tanmoy and Qiu, Taotao},
  title = {Tensor perturbations from bounce inflation scenario in f(Q) gravity},
  journal = {Sci.China Phys.Mech.Astron.},
  volume = {67},
  number = {2},
  pages = {220413},
  year = {2024},
  doi = {10.1007/s11433-023-2275-0},
  eprint = {2308.00647},
  archivePrefix = {arXiv},
  primaryClass = {hep-th},
}

@article{Qiu2011BouncingGalileon,
  author = {Qiu, Taotao and Evslin, Jarah and Cai, Yi-Fu and Li, Mingzhe and Zhang, Xinmin},
  title = {Bouncing Galileon Cosmologies},
  journal = {JCAP},
  volume = {10},
  pages = {036},
  year = {2011},
  doi = {10.1088/1475-7516/2011/10/036},
  eprint = {1108.0593},
  archivePrefix = {arXiv},
  primaryClass = {hep-th},
}

@article{Zhu2021DHOSTPerturbations,
  author = {Zhu, Mian and Ilyas, Amara and Zheng, Yunlong and Cai, Yi-Fu and Saridakis, Emmanuel N.},
  title = {Scalar and tensor perturbations in DHOST bounce cosmology},
  journal = {JCAP},
  volume = {11},
  number = {11},
  pages = {045},
  year = {2021},
  doi = {10.1088/1475-7516/2021/11/045},
  eprint = {2108.01339},
  archivePrefix = {arXiv},
  primaryClass = {gr-qc},
}

@article{CaiWilsonEwing2014Bounce,
  author = {Cai, Yi-Fu and Wilson-Ewing, Edward},
  title = {Non-singular bounce scenarios in loop quantum cosmology and the effective field description},
  journal = {JCAP},
  volume = {03},
  pages = {026},
  year = {2014},
  doi = {10.1088/1475-7516/2014/03/026},
  eprint = {1402.3009},
  archivePrefix = {arXiv},
  primaryClass = {gr-qc},
}

@article{Ilyas2020DHOSTBounce,
  author = {Ilyas, Amara and Zhu, Mian and Zheng, Yunlong and Cai, Yi-Fu and Saridakis, Emmanuel N.},
  title = {DHOST Bounce},
  journal = {JCAP},
  volume = {09},
  pages = {002},
  year = {2020},
  doi = {10.1088/1475-7516/2020/09/002},
  eprint = {2002.08269},
  archivePrefix = {arXiv},
  primaryClass = {gr-qc},
}

@article{BhattacharyaCaiDas2013RadiationBounce,
  author = {Bhattacharya, Kaushik and Cai, Yi-Fu and Das, Suratna},
  title = {Lee-Wick radiation induced bouncing universe models},
  journal = {Phys.Rev.D},
  volume = {87},
  number = {8},
  pages = {083511},
  year = {2013},
  doi = {10.1103/PhysRevD.87.083511},
  eprint = {1301.0661},
  archivePrefix = {arXiv},
  primaryClass = {hep-th},
}

@article{Huang2016ElectroweakEchoes,
  author = {Huang, Fa Peng and Wan, Youping and Wang, Dong-Gang and Cai, Yi-Fu and Zhang, Xinmin},
  title = {Hearing the echoes of electroweak baryogenesis with gravitational wave detectors},
  journal = {Phys.Rev.D},
  volume = {94},
  number = {4},
  pages = {041702},
  year = {2016},
  doi = {10.1103/PhysRevD.94.041702},
  eprint = {1601.01640},
  archivePrefix = {arXiv},
  primaryClass = {hep-ph},
}

@article{Jiang:2015qor,
    author = "Jiang, Hongliang and Liu, Tao and Sun, Sichun and Wang, Yi",
    title = "{Echoes of Inflationary First-Order Phase Transitions in the CMB}",
    eprint = "1512.07538",
    archivePrefix = "arXiv",
    primaryClass = "astro-ph.CO",
    doi = "10.1016/j.physletb.2016.12.029",
    journal = "Phys. Lett. B",
    volume = "765",
    pages = "339--343",
    year = "2017"
}

@article{Zou:2025sow,
    author = "Zou, Jintao and Zhu, Zhiqing and Zhao, Zizhuo and Bian, Ligong",
    title = "{Numerical simulations of density perturbation and gravitational wave production from cosmological first-order phase transition}",
    eprint = "2502.20166",
    archivePrefix = "arXiv",
    primaryClass = "hep-ph",
    doi = "10.1007/s11433-026-2971-y",
    journal = "Sci. China Phys. Mech. Astron.",
    volume = "69",
    number = "7",
    pages = "270412",
    year = "2026"
}

@article{Li:2023yzq,
    author = "Li, Yang and Jia, Yongtao and Bian, Ligong",
    title = "{Numerical simulation of domain wall and first-order phase transition in an expanding universe}",
    eprint = "2304.05220",
    archivePrefix = "arXiv",
    primaryClass = "hep-ph",
    doi = "10.1088/1475-7516/2025/02/038",
    journal = "JCAP",
    volume = "02",
    pages = "038",
    year = "2025"
}

@article{Bian:2025twi,
    author = "Bian, Ligong and Di, Yuefeng and Jia, Yongtao and Li, Yang and Zeng, Kehao",
    title = "{Numerical simulations on First-order phase transition through thermal fluctuation}",
    eprint = "2505.15360",
    archivePrefix = "arXiv",
    primaryClass = "hep-ph",
    month = "5",
    year = "2025"
}

@article{Bian:2026xdm,
    author = "Bian, Ligong and Chen, Guangshang and Li, Song and Wang, Hongxin and Xiao, Yang and Yang, Jin Min and Zhang, Yang",
    title = "{Gravitational Wave Signature of Aspherical Bubbles Driven by Thermal Fluctuation}",
    eprint = "2601.15933",
    archivePrefix = "arXiv",
    primaryClass = "hep-ph",
    month = "1",
    year = "2026"
}

@article{Zou:2026hnb,
    author = "Zou, Jintao and Zhao, Zizhuo and Jia, Yongtao and Bian, Ligong",
    title = "{Gravitational waves from strong first-order phase transitions in an expanding Universe}",
    eprint = "2610.14806",
    archivePrefix = "arXiv",
    primaryClass = "astro-ph.CO",
    month = "10",
    year = "2026"
}

@article{Di:2020kbw,
    author = "Di, Yuefeng and Wang, Jialong and Zhou, Ruiyu and Bian, Ligong and Cai, Rong-Gen and Liu, Jing",
    title = "{Magnetic Field and Gravitational Waves from the First-Order Phase Transition}",
    eprint = "2012.15625",
    archivePrefix = "arXiv",
    primaryClass = "astro-ph.CO",
    doi = "10.1103/PhysRevLett.126.251102",
    journal = "Phys. Rev. Lett.",
    volume = "126",
    number = "25",
    pages = "251102",
    year = "2021"
}

@article{Zhu:2025pht,
    author = "Zhu, Yongzhao and Liu, Jie and Qin, Renhui and Bian, Ligong",
    title = "{Theoretical uncertainties in first-order electroweak phase transitions}",
    eprint = "2503.19566",
    archivePrefix = "arXiv",
    primaryClass = "hep-ph",
    doi = "10.1103/f4gr-hycg",
    journal = "Phys. Rev. D",
    volume = "112",
    number = "1",
    pages = "015018",
    year = "2025"
}

@article{Liu:2025ipj,
    author = "Liu, Jie and Qin, Renhui and Bian, Ligong",
    title = "{Gauge-invariant bubble nucleation and gravitational waves from first-order electroweak phase transitions}",
    eprint = "2512.05565",
    archivePrefix = "arXiv",
    primaryClass = "hep-ph",
    doi = "10.1103/45ks-x47h",
    journal = "Phys. Rev. D",
    volume = "114",
    number = "3",
    pages = "L031703",
    year = "2026"
}

@article{Liu:2026ask,
    author = "Liu, Jie and Qin, Renhui and Bian, Ligong",
    title = "{Towards accurate gravitational wave predictions: gauge-invariant nucleation in the electroweak phase transition}",
    eprint = "2601.05793",
    archivePrefix = "arXiv",
    primaryClass = "hep-ph",
    doi = "10.1007/JHEP10(2026)086",
    journal = "JHEP",
    volume = "10",
    pages = "086",
    year = "2026"
}
\end{document}